\documentclass[aps,prb,superscriptaddress,reprint,floatfix,longbibliography,amsfonts,amsmath,amssymb]{revtex4-2}
\usepackage{graphicx}
\usepackage{hyperref}
\usepackage{epstopdf}
\usepackage[note-name=, use-sort-key = false]{notes2bib}
\usepackage{color}
\usepackage{pifont}
\usepackage{array}
\usepackage{pdfpages}
\usepackage[version=4]{mhchem}
\usepackage{placeins}

\hypersetup{
    colorlinks = true,
    citecolor = blue,
    bookmarksnumbered = true,
    urlcolor = blue
}

\makeatletter
\AtBeginDocument{\let\LS@rot\@undefined}
\makeatother

\newcommand{\ti}{\ce{CsBaTi3F12}}
\newcommand{\ch}{\ce{CsBaCr3F12}}
\newcommand{\fe}{\ce{CsBaFe3F12}}

\begin{document}

\title{Towards a quantum ruby lattice antiferromagnet}

\author{Pratyay Ghosh}
\affiliation{Institute of Physics, Ecole Polytechnique F\'ed\'erale de Lausanne (EPFL), CH-1015 Lausanne, Switzerland}

\author{Daniel Guterding}
\affiliation{Technische Hochschule Brandenburg, Magdeburger Straße 50, 14770 Brandenburg an der Havel, Germany}

\author{Akira Matsuo}
\affiliation{Institute for Solid State Physics, The University of Tokyo, Kashiwa, Chiba
277-8581, Japan}
\author{Koichi Kindo}
\affiliation{Institute for Solid State Physics, The University of Tokyo, Kashiwa, Chiba
277-8581, Japan}

\author{Taketo Nakatani}
\affiliation{Department of Chemistry, Graduate School of Science, Kyoto University, Kyoto
606-8502, Japan}
\author{Chishiro Michioka}
\affiliation{Department of Chemistry, Graduate School of Science, Kyoto University, Kyoto
606-8502, Japan}

\author{Harald O. Jeschke}
\email{jeschke@okayama-u.ac.jp}
\affiliation{Research Institute for Interdisciplinary Science, Okayama University, Okayama 700-8530, Japan}

\author{Hiroaki Ueda}
\email{weda@mat.shimane-u.ac.jp}
\affiliation{Co-Creation Institute for Advanced Materials, Shimane University, Matsue, Shimane
690-8504 Japan}

\begin{abstract}
The ruby lattice, an Archimedean tiling of triangles, squares, and hexagons, is predicted to host exotic phases such as quantum spin liquids, valence-bond crystals, and magnetization plateaus. Its topologically ordered phases have also made it prominent in the context of quantum computing. While some of us recently identified two chromium and iron fluorides as classical antiferromagnets on the ruby lattice, a quantum analogue has so far been missing. Here, we synthesize {\ti}, in which Ti$^{3+}$ ions with $S=\frac{1}{2}$ form a nearly perfect ruby lattice. Thermodynamic and high-field magnetization measurements show no signature of magnetic order down to 2\,K. Using density functional theory based energy mapping, we find all nearest-neighbour couplings of the Heisenberg Hamiltonian to be antiferromagnetic. However, the distortions of the ruby lattice result in a Hamiltonian characterized by unusual spin chains of alternating squares and triangles. Using a combination of tensor network techniques we show that {\ti} has a gapped ground state and features a sequence of quantum plateaus at $\frac{1}{3}$ and $\frac{2}{3}$ of the saturation magnetization.
\end{abstract}

\maketitle

\textit{Introduction.}---The ruby lattice, a two-dimensional network of triangles that are connected via squares~\cite{Lin1983,Suding1999,Richter2004}, has attracted considerable attention in recent years as a platform for engineered quantum matter. Verresen \textit{et al.}~predicted that Rydberg atoms placed on the sites of the ruby lattice realize a $\mathbb{Z}_2$ quantum spin liquid with the topological order of the toric code~\cite{Verresen2021}, which is of interest for fault-tolerant quantum memories. Shortly afterwards, signatures of this state were observed on a programmable quantum simulator with 219 atoms~\cite{Semeghini2021}, and its dynamical preparation as well as the underlying emergent $\mathbb{Z}_2$ gauge theories were analyzed in detail~\cite{Giudici2022,Samajdar2023}. Furthermore, two-body spin models on the ruby lattice have been shown to host topological color codes~\cite{Bombin2009} and Kitaev-type spin liquids~\cite{Jahromi2016,Verresen2022}. Interestingly, a spin-$\frac{1}{2}$ XXZ model on the ruby lattice encodes the Kitaev honeycomb model, which opens a route towards such states in solid-state systems~\cite{Verresen2022}.

\begin{figure}[t]
\includegraphics[width=\columnwidth]{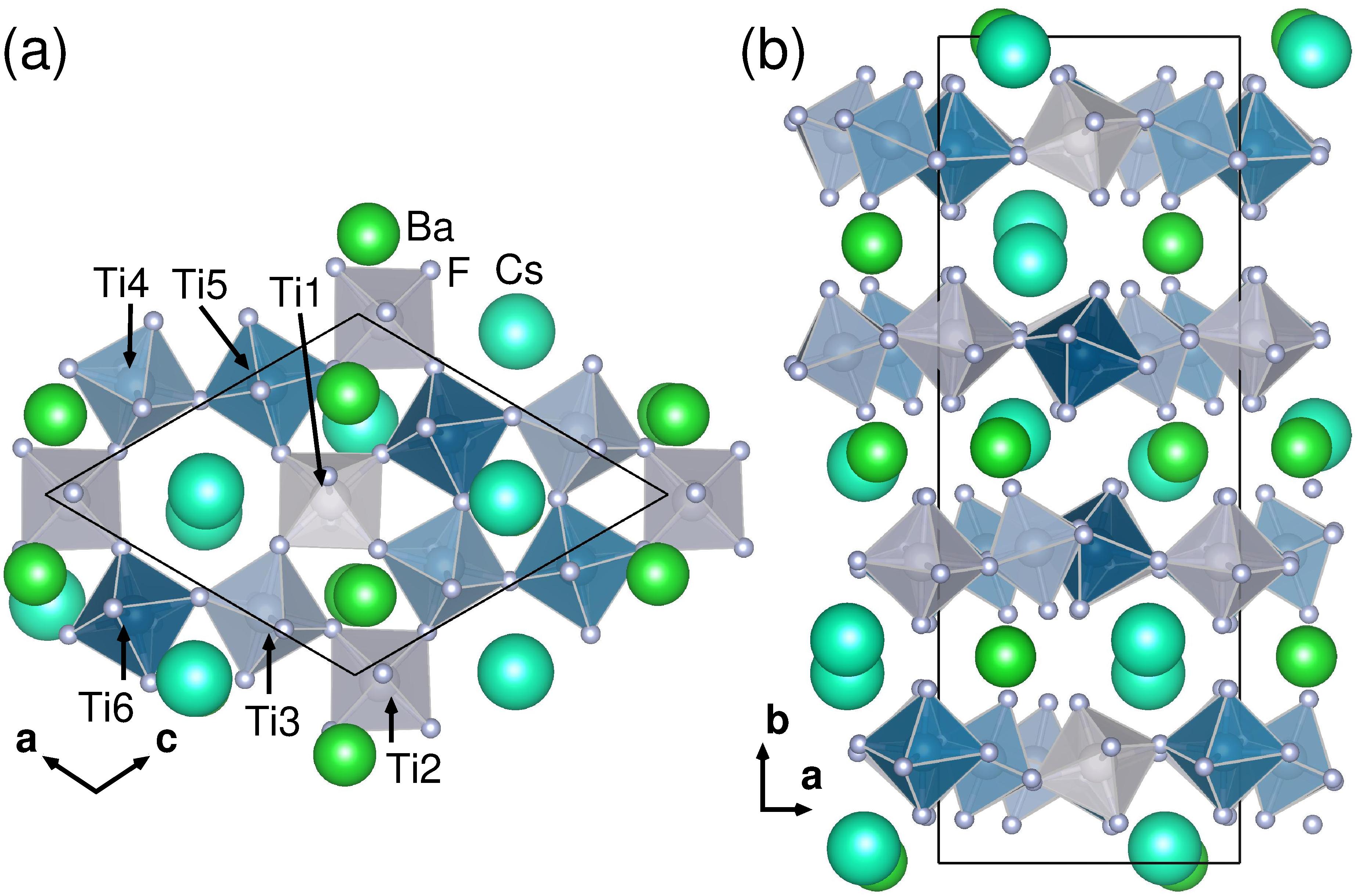}
\caption{Crystal structure of {\ti}. (a) View along the crystallographic $b$ axis, showing the ruby layer formed by corner-sharing \ce{TiF6} octahedra. The six inequivalent Ti sites are labelled Ti1-Ti6. (b) View along $c$, showing the stacking of the layers along $b$, separated by Cs (turquoise) and Ba (green) ions. Small spheres denote F ions, and black outlines indicate the unit cell.}
\label{fig:structure}
\end{figure}

\begin{figure*}[t]
\includegraphics[width=\textwidth]{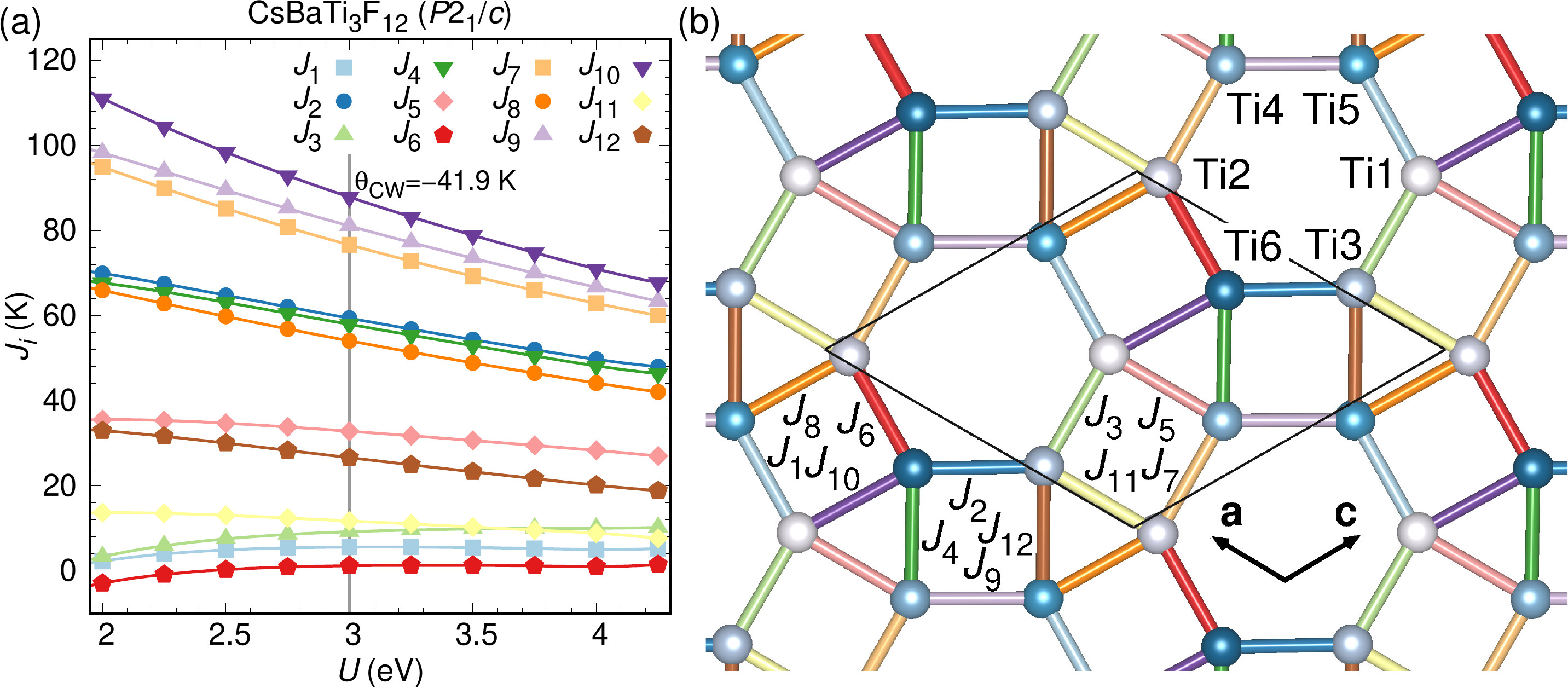}
\caption{Exchange interactions and paths of {\ti}. (a) Values of the twelve nearest neighbour exchange interactions $J_1$-$J_{12}$ determined from DFT energy mapping as a function of on-site interaction strength $U$. The grey vertical line indicates the value of $U$ at which the Heisenberg Hamiltonian reproduces the experimental Curie-Weiss temperature $\theta_{\rm CW} = -41.9$\,K. (b) The ruby layer formed by the six inequivalent Ti sites, with the exchange paths colored as in (a) and the unit cell indicated by black lines.}
\label{fig:structurecouplings}
\end{figure*}

In the context of quantum magnetism, the ruby lattice is equally interesting. Classical Heisenberg spins on this lattice order in a coplanar state with $120^\circ$ angles on each triangle~\cite{Farnell2011}. Since the ruby lattice is topologically the same as the maple-leaf lattice without its dimer bonds, the $S=\frac{1}{2}$ case has been studied as an end point of the maple-leaf model~\cite{Ghosh2022}. Most of these studies find that the order survives, albeit with a strongly reduced moment~\cite{Farnell2011,Gresista2023,Beck2024,Ghosh2022,Beck2024,Nyckees2026,Ebert2026}. However, Schmoll \textit{et al.}~report a non-magnetic phase that extends down to the ruby lattice~\cite{Schmoll2024}, and an earlier tensor network study found a threefold-degenerate valence bond crystal~\cite{Jahromi2020}. Quantum fluctuations, which are known to destabilize magnetic order on frustrated lattices~\cite{Balents2010,Savary2017,Lacroix2011}, therefore may not be sufficient on their own to melt the order of the nearest-neighbour ruby antiferromagnet. With additional frustration, however, the picture changes: Ghosh and Mila recently showed that equal first- and second-neighbour couplings stabilize a gapped, threefold-degenerate simplex crystal, in which pairs of neighbouring triangles form strongly correlated units, together with magnetization plateaus at $\frac{1}{3}$, $\frac{1}{2}$, and $\frac{2}{3}$ of saturation~\cite{Ghosh2026}. Gapped and gapless spin liquids have also been proposed for related models~\cite{Maity2026}. A spin-$\frac{1}{2}$ material that would allow testing these predictions has, however, not been available so far.

In a previous work~\cite{Jeschke2026}, some of us showed that the layered fluorides {\fe}\cite{Renaudin1991} and {\ch}~\cite{Ferey1989} realize ruby lattice antiferromagnets, and we determined their exchange Hamiltonians from first principles. With $S=\frac{5}{2}$ and $S=\frac{3}{2}$, these compounds are, however, essentially classical magnets. It is therefore natural to ask whether a spin-$\frac{1}{2}$ member of the same structural family exists. In Ref.~\cite{Jeschke2026}, we suggested to replace the magnetic ion by Ti$^{3+}$, which carries $S=\frac{1}{2}$ and is known to form corner-sharing fluoride networks, such as the kagome layers in \ce{Cs2KTi3F12} and related compounds~\cite{Goto2016,Shirakami2019,Jeschke2019}.

In this Letter we report the synthesis of {\ti} and characterize it by magnetic susceptibility, specific heat, and pulsed-field magnetization measurements. Using these experimental techniques combined with density functional theory (DFT) energy mapping as in Ref.~\cite{Jeschke2026}, we show that (i) the Ti$^{3+}$ ions form a nearly ideal ruby lattice, but with exchange couplings that differ by almost two orders of magnitude. This effectively decomposes the ruby lattice into chains of triangles and squares. Our density matrix renormalization group (DMRG) and finite-temperature tensor network calculations show that (ii) this model has a gapped valence-bond ground state that resembles the simplex crystal of Ref.~\cite{Ghosh2026}, even though second-neighbour couplings are negligible, (iii) its specific heat exhibits a pronounced low-temperature anomaly, and (iv) its magnetization curve has plateaus at $\frac{1}{3}$ and $\frac{2}{3}$ of saturation, which we compare to the experimental data up to 62\,T.

\textit{Synthesis and crystal structure.}---Polycrystalline samples of {\ti} were synthesized by solid-state reaction of \ce{CsF}, \ce{BaF2} and \ce{TiF3} in \ce{Cu} or \ce{Ni} tubes.
The ends of the tubes were folded over, flattened, and hermetically sealed and then the tubes were heated.
The entire procedure was carried out within an argon-filled glovebox equipped with electric furnaces.
The starting materials were dried or purified before use. 
The crystal structure was determined by single-crystal X-ray diffraction analysis using a tiny single crystal found in the polycrystalline sample.
Intensity data were collected at room temperature on a Rigaku XtaLAB mini II diffractometer equipped with a Mo K$\alpha$ radiation source.
The structure was solved by the intrinsic phasing method using SHELXT~\cite{Shelxt} and refined by full-matrix least-squares on ($F^{2}$) using SHELXL~\cite{Shelxl} within the Olex2 graphical interface~\cite{Olex2}.
{\ti} crystallizes in the monoclinic space group $P2_1/c$~\cite{Supplement}, a lower symmetry than the $C2/c$ structure of its Cr and Fe analogues~\cite{Ferey1989,Renaudin1991}. As in those compounds, corner-sharing \ce{TiF6} octahedra form \ce{Ti3F12} layers in the $ac$ plane, with the Ti sites forming a ruby lattice [Fig.~\ref{fig:structure}(a)]. These layers are stacked along $b$ and separated by Cs and Ba
ions [Fig.~\ref{fig:structure}(b)]. Cation ordering between Cs and Ba breaks the threefold rotational symmetry, resulting in a monoclinic distortion and making three Ti sites.  In addition, tilting of \ce{TiF6} octahedra lifts the $C$-centering translation, splitting the three Ti sites into six independent Ti sites.  Then a ruby lattice has twelve inequivalent nearest-neighbour bonds [Fig.~\ref{fig:structurecouplings}(b)]: the triangles Ti1-Ti4-Ti6 ($J_4$, $J_5$, $J_{10}$) and Ti2-Ti3-Ti5 ($J_8$, $J_{11}$, $J_{12}$) are linked by the hexagon bonds $J_1$, $J_2$, $J_3$, $J_6$, $J_7$ and $J_9$ (Table~\ref{tab:couplings}). Geometrically, the distortion of the ruby lattice is weak: the Ti-Ti distances vary only between $3.71$ and $3.81$\,{\AA} and the Ti-F-Ti angles between $134.5^\circ$ and $146.0^\circ$.

\begin{table}[tb]
\caption{Nearest-neighbour Heisenberg couplings of {\ti} at $U=3$\,eV from DFT energy mapping. The exchange paths are labelled by increasing Ti-Ti distance $d$. The labels {\it tri} and {\it hex} denote bonds belonging to the triangles and hexagons of the ruby lattice. All further couplings are smaller than 0.61\,K in magnitude. }
\label{tab:couplings}
\begin{ruledtabular}
\begin{tabular}{ccccc}
name & $d$ (\AA) & bond & $J$ (K) & $J_i/J_{10}$\\
\hline
$J_1$    & 3.7106 & Ti1-Ti5 hex & 5.6(2)  & 0.064\\
$J_2$    & 3.7156 & Ti3-Ti6 hex & 59.4(1) & 0.676\\
$J_3$    & 3.7230 & Ti1-Ti3 hex & 9.2(2)  & 0.105\\
$J_4$    & 3.7366 & Ti4-Ti6 tri & 58.0(1) & 0.659\\
$J_5$    & 3.7509 & Ti1-Ti4 tri & 32.8(1) & 0.374\\
$J_6$    & 3.7513 & Ti2-Ti6 hex & 1.2(1)  & 0.014\\
$J_7$    & 3.7560 & Ti2-Ti4 hex & 76.6(1) & 0.872\\
$J_8$    & 3.7570 & Ti2-Ti5 tri & 54.1(1) & 0.615\\
$J_9$    & 3.7680 & Ti4-Ti5 hex & 81.1(1) & 0.923\\
$J_{10}$ & 3.7748 & Ti1-Ti6 tri & 87.9(2) & 1 \\
$J_{11}$ & 3.8046 & Ti2-Ti3 tri & 11.8(1) & 0.134\\
$J_{12}$ & 3.8100 & Ti3-Ti5 tri & 26.6(2) & 0.303\\
\end{tabular}
\end{ruledtabular}
\end{table}

\begin{figure}[t]
\includegraphics[width=\columnwidth]{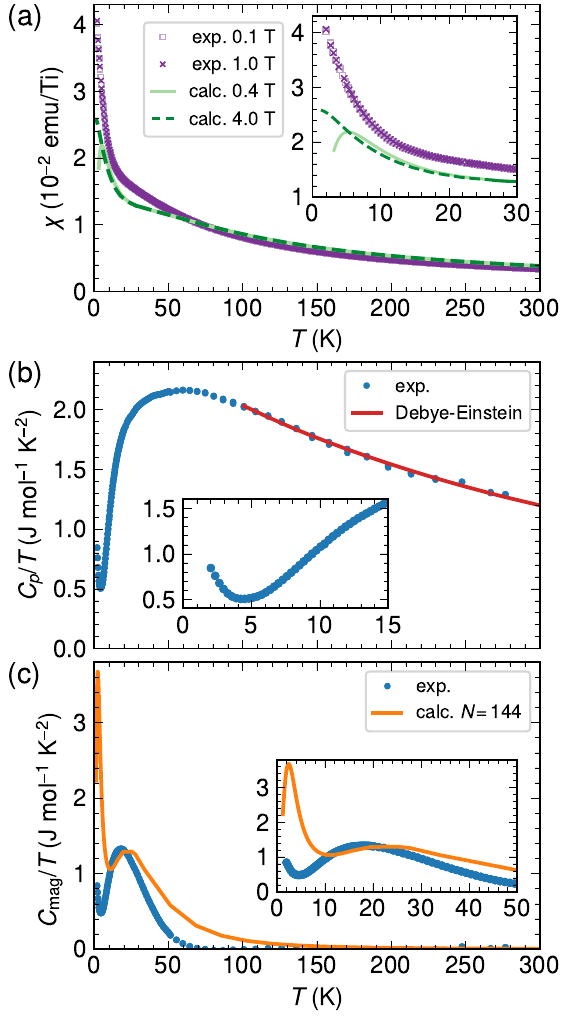}
\caption{(a) Magnetic susceptibility $\chi=M/H$ of {\ti} measured in fields of 0.1 and 1\,T (symbols), compared with finite-temperature tensor network results for the triangle-square chain model at $\mu_0H\approx 0.4$ and 4\,T (lines, $N=144$ sites). (b) Specific heat $C_p/T$ of {\ti} (blue) and Debye-Einstein fit of the lattice contribution for $T\geq 100$\,K (red line). (c) Magnetic specific heat $C_{\rm mag}/T$ after subtraction of the lattice contribution (blue), compared with the tensor network result for the triangle-square chain model (orange, $N=144$).}
\label{fig:sus}
\end{figure}

\textit{Experimental characterization.}---The magnetic susceptibility $\chi(T)$, measured between 2 and 350\,K in fields of 0.1 and 1\,T using a Quantum Design MPMS-XL system in Research Center for Low Temperature and Materials Sciences, Kyoto University, is shown in Fig.~\ref{fig:sus}(a). A Curie-Weiss fit yields an effective moment of $1.74\,\mu_B$ per Ti, consistent with $S=\frac{1}{2}$ and $g\approx 2$, and an antiferromagnetic Curie-Weiss temperature $\theta_{\rm CW}=-41.9$\,K. Neither $\chi(T)$ nor its field dependence shows any sign of magnetic order down to 2\,K. Instead, $\chi$ increases monotonically on cooling, with a Curie-like upturn below about 20\,K that is identical for 0.1 and 1\,T.

The specific heat $C_p(T)$ measured using a Quantum Design PPMS-14LHS system, likewise shows no $\lambda$-type anomaly [Fig.~\ref{fig:sus}(b)]. To isolate the magnetic contribution, we fit $C_p/T$ above 100\,K with a Debye-Einstein model and subtract the extrapolated lattice background~\cite{Supplement}. The resulting $C_{\rm mag}/T$ [Fig.~\ref{fig:sus}(c)] exhibits a broad maximum around 18\,K, signaling the build-up of short-range antiferromagnetic correlations, and an upturn below about 5\,K, which indicates a second, lower energy scale that lies at the lower edge of our accessible temperature range.

\begin{figure}[t]
\includegraphics[width=\columnwidth]{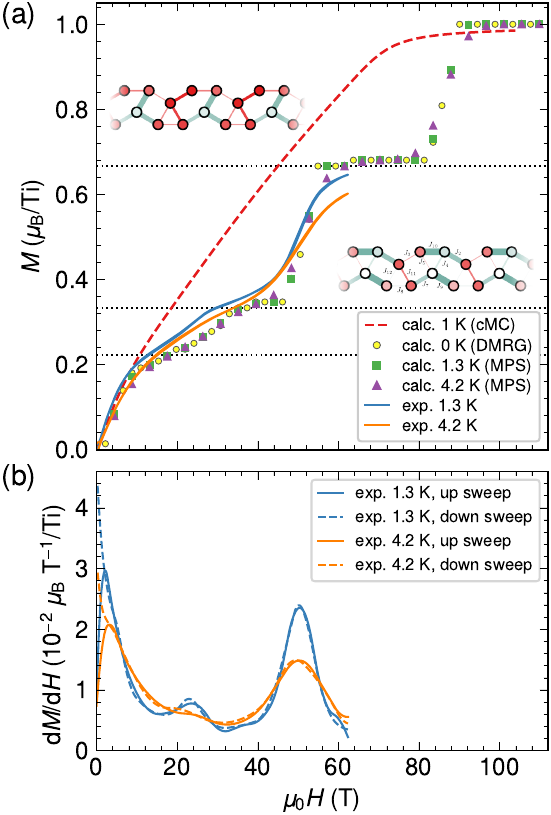}
\caption{(a) Magnetization $M$ of {\ti} measured in pulsed fields at $T=1.3$ and 4.2\,K, compared with tensor network results for the triangle-square chain model at $T=0$, 1.3 and 4.2\,K and with classical Monte Carlo (cMC, with field rescaled by a factor $1/\sqrt{3}$). Dotted lines mark $M/M_s=\frac{2}{9}$, $\frac{1}{3}$ and $\frac{2}{3}$. Insets show spin correlations in the $\frac{1}{3}$ and $\frac{2}{3}$ plateau states, where red bonds are ferromagnetic and green bonds are antiferromagnetic. (b) Field derivatives ${\rm d}M/{\rm d}H$ were obtained analytically from cubic smoothing splines fitted separately to the up and down sweep magnetization data with a smoothing tolerance of $3\times10^{-4}\,\mu_{\rm B}$/Ti. Solid and dashed lines denote the up and down sweeps, respectively.}
\label{fig:mag}
\end{figure}

High-field magnetization measurements up to 62\,T were performed at 1.3 and 4.2\,K using an induction method with a multilayer pulsed magnet at the International Mega-Gauss Science Laboratory of the Institute for Solid State Physics, the University of Tokyo.
As shown in Fig.~\ref{fig:mag}, $M$ rises steeply below about 10\,T and then grows with a reduced slope, reaching a minimum of ${\rm d}M/{\rm d}H$ around 31-34\,T where $M\approx M_s/3$. A pronounced maximum of ${\rm d}M/{\rm d}H$ at about 50\,T is followed by a renewed flattening as $M$ approaches $\frac{2}{3}M_s$ near 62\,T. These features sharpen between 4.2 and 1.3\,K, and at 1.3\,K a weak additional anomaly appears near 24\,T.

\textit{Density functional theory calculations.}---To understand these observations, we determine the Heisenberg Hamiltonian
\begin{equation}
H=\sum_{i<j} J_{ij}\, \mathbf{S}_i\cdot\mathbf{S}_j
\label{eq:hamiltonian}
\end{equation}
of {\ti} via DFT energy mapping~\cite{Jeschke2019,Guterding2016,Ghosh2019,Jeschke2026,Zhang2026}. We use the full-potential local orbital basis~\cite{Koepernik1999}, the generalized gradient approximation~\cite{Perdew1996}, and DFT+$U$~\cite{Liechtenstein1995} with $J_{\rm H}=0.64$\,eV~\cite{Mizokawa1996}, and fit the total energies of 80 spin configurations in the primitive cell of {\ti} with symmetry removed to Eq.~\eqref{eq:hamiltonian}. Figure~\ref{fig:structurecouplings}(a) shows that all twelve nearest-neighbour couplings are antiferromagnetic for $U\gtrsim 2.5$\,eV. We fix the energy scale at $U=3$\,eV, where the calculated Curie-Weiss temperature matches the experimental $\theta_{\rm CW}=-41.9$\,K. The resulting couplings are listed in Table~\ref{tab:couplings}. The strongest bonds, $J_{10}=87.9$\,K, $J_9=81.1$\,K and $J_7=76.6$\,K, are accompanied by very weak ones, $J_3=9.2$\,K, $J_1=5.6$\,K and $J_6=1.2$\,K. The square diagonals are weakly ferromagnetic with $|J|\leq 0.61$\,K, and interlayer couplings are below 0.15\,K. Thus, despite the nearly ideal ruby geometry, the nearest-neighbour couplings vary by almost two orders of magnitude and show no simple correlation with the Ti-F-Ti angle.

To understand this variation, we have constructed a Wannier model of the Ti $3d$ bands and estimated the couplings with a two-site superexchange calculation~\cite{Supplement}. In each compressed \ce{TiF6} octahedron, the lowest crystal-field level is $d_{xy}$, whose lobes lie approximately within the ruby layer. With one electron in this orbital per Ti, the superexchange estimates reproduce the order of all twelve couplings in Table~\ref{tab:couplings}. Each coupling is then the sum of an antiferromagnetic kinetic exchange $J_{\rm AFM}\approx4t^2/U$, where $t$ is the $d_{xy}$-$d_{xy}$ hopping via the bridging fluorine, and a ferromagnetic Hund's-rule contribution $J_{\rm FM}$ from hopping into empty orbitals. Both are controlled by the bending of the Ti-F-Ti bridge within the ruby layer rather than by the full Ti-F-Ti angle. A stronger in-layer bend reduces $t$, from 112\,meV for $J_{10}$ to 62\,meV for $J_3$, and increases the hopping into the empty $d_{x^2-y^2}$ orbital, which strengthens $J_{\rm FM}$. For the weakest bonds, $J_1$, $J_3$, $J_6$ and $J_{11}$, which have the largest in-layer bend~\cite{Supplement}, the two contributions nearly cancel.

\begin{figure}[t]
\includegraphics[width=\columnwidth]{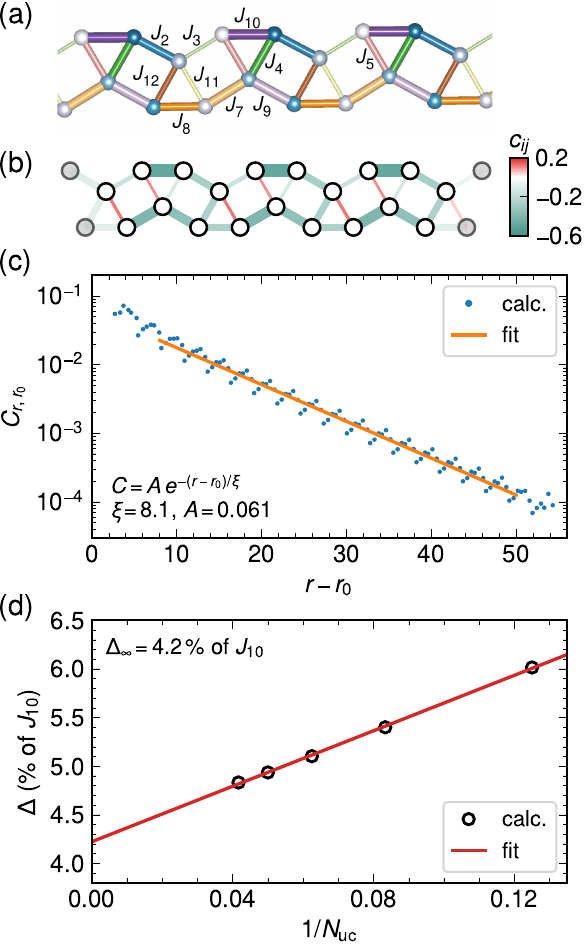}
\caption{(a) Triangle-square chain obtained by discarding $J_1$ and $J_6$. Line widths indicate the coupling strengths. (b) Nearest-neighbour spin correlations $c_{ij}=\langle\mathbf{S}_i\cdot\mathbf{S}_j\rangle$ in the DMRG ground state. (c) Spin-spin correlation $C_{r r_0}$ as a function of distance $r-r_0$ for $N=240$ sites ($N_{\rm uc}=40$). The line is an exponential fit. (d) Spin gap $\Delta$ in units of $J_{10}$ versus inverse number of unit cells $1/N_{\rm uc}$, with a linear extrapolation.}
\label{fig:DMRG}
\end{figure}

The two weakest couplings, $J_1$ and $J_6$, both belong to the same square of the ruby lattice. Discarding them cuts every hexagon and decomposes the ruby layer into chains of alternating edge-sharing triangles and squares [Fig.~\ref{fig:DMRG}(a)] running along the crystallographic $c$ axis, which are coupled by $J_1$ and $J_6$ in the full structure. The classical ground state of the full Hamiltonian, obtained by Luttinger-Tisza analysis~\cite{Luttinger1946,Schmidt2022} and classical Monte Carlo (cMC) simulations~\cite{Metropolis1953,Hastings1970,AlzateCardona2019,Kadena1994}, is a commensurate antiferromagnet with propagation vector $q=(0,0,0.5)$ in reciprocal-lattice units of the primitive monoclinic cell, corresponding to a doubling of the magnetic period along $c$. Within each ruby layer, the spins are nearly collinear: they align parallel across $J_5$ and $J_{11}$, the weakest edge of each inequivalent triangle, and antiparallel across all other nearest-neighbour bonds~\cite{Supplement}. The strongly unequal exchanges thus accommodate triangular frustration primarily on these two bonds. The classical magnetization curve is featureless up to saturation [Fig.~\ref{fig:mag}(a)].

\textit{Quantum many-body calculations.}---We treat the quantum spin system comprised of the triangle-square chain with DMRG~\cite{White1992,Schollwoeck2011} for finite chains up to $N=240$ sites. The simulations are performed using the ITensor library~\cite{itensor}, exploiting $U(1)$ symmetry and retaining a bond dimension of up to $1600$. The ground state is a valence-bond state [Fig.~\ref{fig:DMRG}(b)]: the strongest bond $J_{10}$ hosts a strong singlet, the spins across $J_5$ and $J_{11}$ are ferromagnetically correlated, and all other bonds are antiferromagnetic. The dominant correlations are those within six-site simplexes formed by two neighbouring triangles connected through $J_3$ and $J_7$. Spin correlations decay exponentially [Fig.~\ref{fig:DMRG}(c)] with a correlation length of about 8 lattice spacings. Given the six-site unit cell, the correlations extend only slightly beyond a single unit cell, which is typical of a gapped system and makes it well suited to matrix product state (MPS) based methods. The finite-size scaling of the spin gap [Fig.~\ref{fig:DMRG}(d)] yields $\Delta\approx 0.043\,J_{10}\approx 3.8$\,K. The low-temperature behaviour of the specific heat is governed by the low-energy excitation spectrum and is therefore closely related to the excitation gap. 

At finite temperature, we use MPS purification~\cite{Verstraete2004,Feiguin2005} for $N=144$ sites. The thermal state is represented as a pure state in an enlarged Hilbert space by introducing an auxiliary degree of freedom for each physical site. Starting from the infinite-temperature purification, finite-temperature states are obtained through imaginary-time evolution of the physical degrees of freedom. We retain a maximum bond dimension of $1600$ during the evolution. Thermal expectation values are evaluated by tracing out the auxiliary degrees of freedom. The calculated $C_{\rm mag}/T$ reproduces the broad maximum around 20\,K and, in addition, displays a sharp peak at about 2.5\,K [Fig.~\ref{fig:sus}(c)], whose high-temperature flank is consistent with the upturn in the experimental data. This peak is not associated with any ordering. 
We interpret this anomaly as a remnant of spontaneous symmetry breaking in the isotropic limit of the triangle-square chain. This interpretation is motivated by the ground-state properties of the Heisenberg model on the ruby lattice, which exhibits spontaneous symmetry breaking~\cite{Ghosh2026}. Our DMRG results for the triangle-square chain with all interactions set equal support this picture: the ground state is well approximated by a product state of singlets on non-overlapping six-site simplexes. The inequivalence of the couplings then turns the associated symmetry-breaking transition into a crossover.
In experiment, the anomaly appears weaker than in the calculation. The calculated susceptibility agrees qualitatively with the experiment at high temperatures (Fig.~\ref{fig:sus}(a)). At 0.4\,T, it shows a maximum around 5\,K followed by the downturn expected for a gapped system, which is absent in the experiment. At 4\,T, above the gap-closing field, the calculated $\chi(T)$ instead increases monotonically, as in the measured data.

The calculated magnetization curves (Fig.~\ref{fig:mag}) exhibit plateaus at $M/M_s=\frac{1}{3}$ and $\frac{2}{3}$ that are stable for all system sizes between $N=48$ and 144 ($N_{\rm uc}=8$-24) and persist at 1.3 and 4.2\,K. Near $\frac{2}{9}$, the $T=0$ curve exhibits a plateau-like feature. Its width changes with system size, so we interpret it as a broad shoulder where the slope of $M(H)$ changes slowly, not as a true plateau. The absence of any plateau in the cMC magnetization identifies both plateaus as quantum effects. The measured $M(H)$ qualitatively follows this sequence, with the region of reduced slope at $M\approx M_s/3$ and the steep rise toward $\frac{2}{3}M_s$ near 50\,T. The theory predicts saturation at $\sim 90$\,T.

\textit{Discussion.}---Our results place {\ti} in an interesting position relative to the $S=\frac{1}{2}$ ruby antiferromagnet. With nearest-neighbour couplings only, the two-dimensional ruby lattice is expected to retain a small ordered moment~\cite{Farnell2011,Gresista2023,Beck2024,Nyckees2026}, and a gapped simplex crystal requires additional second-neighbour frustration~\cite{Ghosh2026}. In {\ti}, the strongly modulated couplings instead reduce the effective dimensionality. Since quantum fluctuations are much stronger in one dimension, the triangle-square chains form a gapped simplex-like ground state without second-neighbour couplings, which are indeed negligible in {\ti} (all couplings beyond $J_{12}$ are below 0.61\,K).

In {\ti}, the inequivalent couplings select one pairing of triangles, across the squares formed by $J_3$, $J_5$, $J_7$ and $J_{11}$. The $\frac{1}{3}$ and $\frac{2}{3}$ plateaus of the frustrated ruby lattice~\cite{Ghosh2026} survive in this quasi-one-dimensional setting, whereas the $\frac{1}{2}$ plateau is absent. Compared to the semiclassical Fe and Cr analogues, for which magnetic order is observed~\cite{Renaudin1991} or predicted~\cite{Jeschke2026}, {\ti} thus shows how $S=\frac{1}{2}$ quantum fluctuations, enhanced by an effective one-dimensionality of exchange interactions, produce a nonmagnetic ground state on a nearly perfect ruby lattice.

Several open questions remain. The absence of a downturn in the measured $\chi(T)$ suggests that the actual gap is smaller than predicted, which may result from uncertainties in the DFT couplings, the neglected interchain couplings $J_1$ and $J_6$ in the many-body calculations, anisotropic exchange on some of the Ti sites~\cite{Supplement}, or from defects and orphan spins that dominate the low-temperature susceptibility. Since the nearest-neighbour ruby antiferromagnet orders, the interchain couplings, of which $J_1=5.6$\,K is comparable to the calculated gap, might also induce magnetic order below the temperatures accessed here. Specific heat and magnetization measurements below 1\,K, inelastic neutron scattering on the predicted gap of $\sim 0.3$\,meV, and local probes such as NMR or $\mu$SR could resolve this question, while magnetization measurements beyond 62\,T could access the full $\frac{2}{3}$ plateau and saturation. Finally, the chemical flexibility of the \ce{CsBa$M$3F12} family~\cite{Jeschke2026} suggests that further members, such as an $S=1$ variant with V$^{3+}$, could tune the ruby lattice antiferromagnet between the classical and the extreme quantum limit.

\begin{acknowledgments}
P.G.~acknowledges financial support from the Swiss National Funds.
D.G.~acknowledges the support of the Investment Bank of the State of Brandenburg (ILB) under Grant No.~86001926, which was co-financed by the European Union through its regional development fund (ERDF).
K.K.~acknowledges support through MEXT Project Grant Number JPMXP1525416692.
H.O.J.~acknowledges support through JSPS KAKENHI Grant No.~25K08460. Part of the computation in this work has been done using the facilities of the Supercomputer Center, the Institute for Solid State Physics, the University of Tokyo.
H.U.~acknowledges support through JSPS KAKENHI No.~26K00656.
\end{acknowledgments}

\section*{Data availability}
The data that support the findings of this article are available from the authors upon reasonable request.

\nocite{Abragam1970, Eschrig2009, Kanamori1963}

\bibliography{ruby}

\clearpage


\section*{Supplementary material}

# Towards a quantum ruby lattice antiferromagnet
# –Supplementary Information–


Pratyay Ghosh,[1] Daniel Guterding,[2] Akira Matsuo,[3] Koichi Kindo,[3] Taketo Nakatani,[4] Chishiro Michioka,[4] Harald O. Jeschke,[5] and Hiroaki Ueda[6]

[1]*Institute of Physics, Ecole Polytechnique Fédérale de Lausanne (EPFL), CH-1015 Lausanne, Switzerland*
[2]*Technische Hochschule Brandenburg, Magdeburger Straße 50, 14770 Brandenburg an der Havel, Germany*
[3]*Institute for Solid State Physics, The University of Tokyo, Kashiwa, Chiba 277-8581, Japan*
[4]*Department of Chemistry, Graduate School of Science, Kyoto University, Kyoto 606-8502, Japan*
[5]*Research Institute for Interdisciplinary Science, Okayama University, Okayama 700-8530, Japan*
[6]*Co-Creation Institute for Advanced Materials, Shimane University, Matsue, Shimane 690-8504 Japan*


## 1. CRYSTAL STRUCTURE

Supplementary Table 1 lists the lattice parameters and fractional atomic coordinates of $CsBaTi_3F_{12}$ determined by room-temperature single-crystal X-ray diffraction.

Supplementary Table 1. Experimentally determined crystal structure of $CsBaTi_3F_{12}$. The lattice parameters of the monoclinic $P2_1/c$ unit cell (No. 14) are $a = 10.16502(15)$ Å, $b = 24.2464(2)$ Å, $c = 10.24928(16)$ Å, $\alpha = \gamma = 90^\circ$, and $\beta = 119.727(2)^\circ$. Fractional coordinates and equivalent isotropic atomic displacement parameters $U_{\mathrm{eq}}$ are listed for all 34 symmetry-inequivalent sites, each on the general Wyckoff position $4e$. Numbers in parentheses indicate standard uncertainties in the last quoted digits.

| Atom | $x$ | $y$ | $z$ | $U_{\mathrm{eq}}\,(Å^2)$ |
|---|---|---|---|---|
| Ba1 | 0.79454(2) | 0.49723(2) | 0.76450(2) | 0.01648(4) |
| Ba2 | 0.77812(2) | 0.75069(2) | 0.77752(2) | 0.01907(4) |
| Cs2 | 0.30374(3) | 0.77015(2) | 0.29365(4) | 0.04574(7) |
| Cs1 | 0.24894(3) | 0.51781(2) | 0.73264(4) | 0.04323(7) |
| Ti1 | 0.47128(6) | 0.62126(2) | 0.55491(6) | 0.01198(10) |
| Ti2 | 1.05664(6) | 0.63547(2) | 0.97771(6) | 0.01189(10) |
| Ti3 | 0.68232(6) | 0.61833(2) | 0.97312(6) | 0.01207(9) |
| Ti4 | 0.84109(6) | 0.62489(2) | 0.55673(6) | 0.01139(9) |
| Ti5 | 1.05261(6) | 0.63467(2) | 0.34227(5) | 0.01227(10) |
| Ti6 | 0.47895(6) | 0.61832(2) | 0.19051(5) | 0.01252(9) |
| F1 | 0.9866(2) | 0.64944(9) | 0.4923(2) | 0.0243(4) |
| F2 | 0.6366(3) | 0.69384(8) | 0.9562(3) | 0.0337(5) |
| F4 | 0.4273(2) | 0.64056(9) | 0.3480(2) | 0.0222(4) |
| F5 | 0.6862(2) | 0.59903(8) | 0.6152(2) | 0.0187(4) |
| F6 | 0.8340(2) | 0.63373(10) | 0.1872(2) | 0.0294(5) |
| F8 | 0.4022(2) | 0.54873(8) | 0.4962(2) | 0.0264(4) |
| F9 | 0.5309(2) | 0.69170(8) | 0.1809(2) | 0.0275(4) |
| F10 | 0.6918(2) | 0.60240(9) | 0.3491(2) | 0.0229(4) |
| F13 | 1.0587(3) | 0.71082(8) | 1.0102(2) | 0.0281(5) |
| F14 | 0.2640(2) | 0.64379(9) | 0.5077(2) | 0.0258(5) |
| F16 | 1.1184(2) | 0.61640(8) | 1.1911(2) | 0.0193(4) |
| F17 | 1.0377(2) | 0.71004(8) | 0.2975(2) | 0.0263(4) |
| F19 | 1.2695(2) | 0.63396(10) | 1.0243(2) | 0.0268(5) |
| F1B | 1.0404(2) | 0.55686(8) | 0.9503(2) | 0.0215(4) |
| F1C | 0.7702(2) | 0.69839(8) | 0.5249(2) | 0.0238(4) |
| F3 | 0.9940(2) | 0.64962(9) | 0.7638(2) | 0.0253(4) |
| F7 | 0.5179(2) | 0.60280(9) | 0.7637(2) | 0.0270(4) |
| F11 | 0.5326(2) | 0.59543(9) | 1.0343(2) | 0.0225(4) |
| F12 | 0.8340(2) | 0.64099(9) | 0.9082(2) | 0.0244(4) |
| F15 | 0.9149(2) | 0.55317(8) | 0.6066(2) | 0.0255(4) |
| F18 | 1.0560(3) | 0.55841(8) | 0.3684(2) | 0.0295(5) |
| F20 | 0.4251(2) | 0.54530(8) | 0.2036(2) | 0.0271(4) |
| F21 | 0.7575(2) | 0.54668(9) | 0.9868(3) | 0.0301(5) |
| F22 | 0.5350(2) | 0.69366(8) | 0.6166(2) | 0.0254(4) |

## 2. DETERMINATION OF THE CURIE-WEISS TEMPERATURE

Supplementary Figure 1 shows the Curie-Weiss fit for $CsBaTi_3F_{12}$. A Curie-Weiss temperature of $\theta = -41.9\,\text{K}$ was found, indicating antiferromagnetic correlations of the Ti $S = 1/2$ moments.

## 3. ADDITIONAL DFT RESULTS

In Supplementary Table 2, we provide the full result of the DFT energy mapping calculations. Exchange paths are identified by the Ti-Ti distance given in the last line. Fig. 2 of the main text shows the first twelve exchange interactions that form the ruby lattice. From Supplementary Table 2, it is clear that longer-range couplings both in the plane as well as between ruby lattice layers are very small.

## 4. LATTICE CONTRIBUTION TO THE SPECIFIC HEAT

We estimate the lattice contribution to the zero-field specific heat of $CsBaTi_3F_{12}$ using a Debye–Einstein model,

$$C_{\mathrm{lat}}(T) = 3nR \left[ w_{\mathrm{D}} D\left(\frac{\Theta_{\mathrm{D}}}{T}\right) + (1 - w_{\mathrm{D}}) E\left(\frac{\Theta_{\mathrm{E}}}{T}\right) \right], \tag{S1}$$

where $n = 17$ is the number of atoms per formula unit, $R = 8.314462618\,\mathrm{J\,mol^{-1}\,K^{-1}}$ is the molar gas constant, and $w_{\mathrm{D}}$ is the relative Debye weight. The dimensionless functions are

$$D(x) = \frac{3}{x^3} \int_0^x \frac{t^4 e^t}{(e^t - 1)^2}\,\mathrm{d}t, \qquad E(x) = \frac{x^2 e^x}{(e^x - 1)^2}. \tag{S2}$$

Both functions approach unity at high temperature, so the total lattice heat capacity approaches $3nR$ per mole of formula units.

We determine $w_{\mathrm{D}}$, $\Theta_{\mathrm{D}}$, and $\Theta_{\mathrm{E}}$ by an unweighted least-squares fit of $C_{\mathrm{lat}}/T$ to the measured $C_p/T$ for $T \geq 100\,\text{K}$, neglecting the magnetic contribution in this temperature interval. The fit yields

$$w_{\mathrm{D}} = 0.620, \qquad \Theta_{\mathrm{D}} \approx 251\,\mathrm{K}, \qquad \Theta_{\mathrm{E}} \approx 691\,\mathrm{K}. \tag{S3}$$

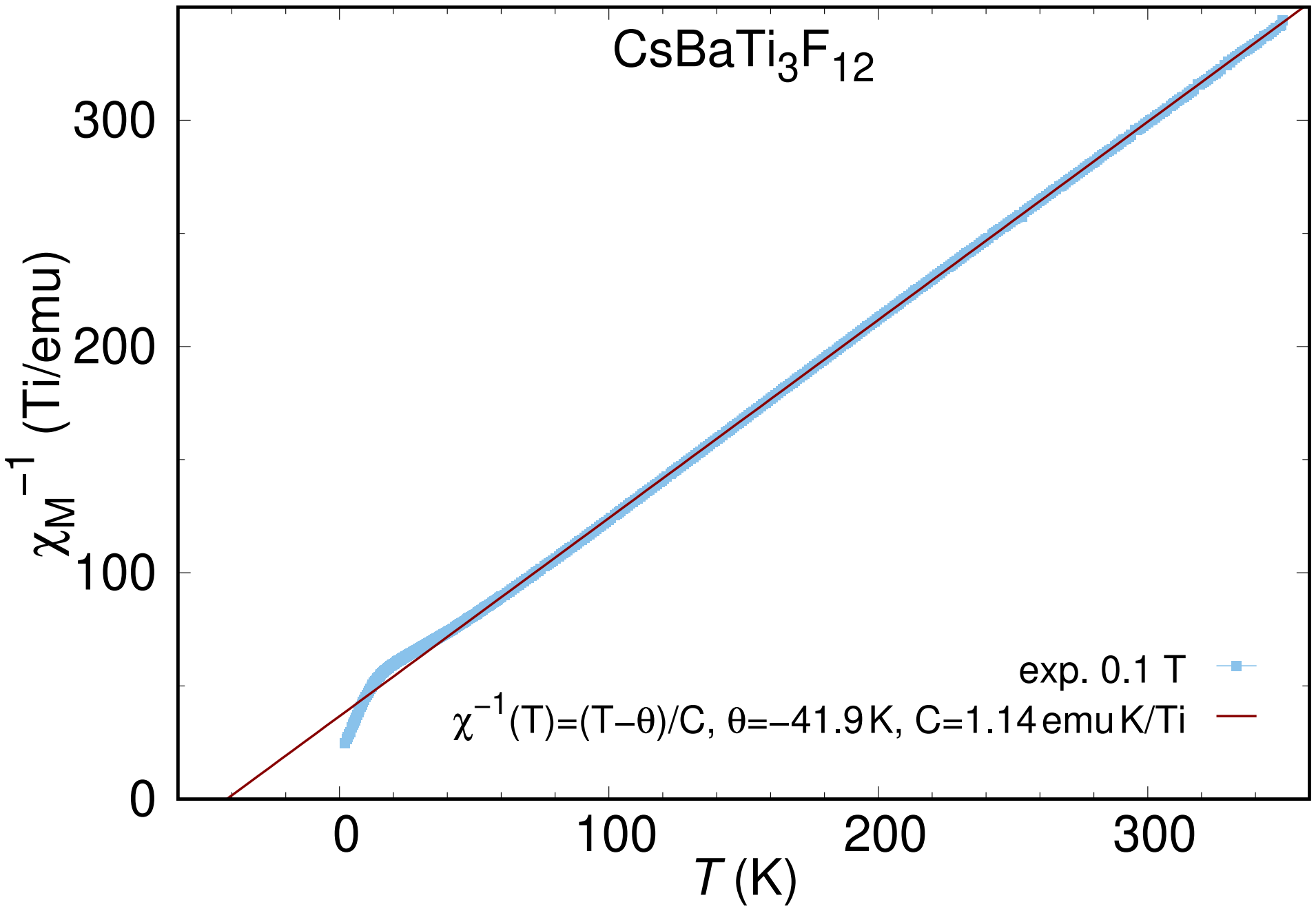


Supplementary Figure 1. Curie-Weiss fit of the magnetic susceptibility of $CsBaTi_3F_{12}$. A linear fit of the inverse of the susceptibility is shown as solid line.

Supplementary Table 2. Exchange couplings of $CsBaTi_3F_{12}$ in $P2_1/c$ space group calculated with DFT+$U$ energy mapping. The set of couplings selected based on the experimental Curie-Weiss temperature $\theta_{\mathrm{CW}} = -41.9$ K is given in bold face.

| $U$ (eV) | $J_1$ (K) | $J_2$ (K) | $J_3$ (K) | $J_4$ (K) | $J_5$ (K) | $J_6$ (K) | $J_7$ (K) | $J_8$ (K) | $J_9$ (K) | $J_{10}$ (K) | $J_{11}$ (K) | $J_{12}$ (K) | $\theta_{\mathrm{CW}}$ (K) |
|---|---|---|---|---|---|---|---|---|---|---|---|---|---|
| 2 | 2.3(4) | 69.9(3) | 3.3(5) | 67.7(2) | 35.5(3) | -2.9(2) | 94.9(1) | 65.9(2) | 98.2(2) | 111.0(4) | 13.7(2) | 32.9(5) | -49.2 |
| 2.25 | 4.0(3) | 67.4(2) | 5.9(4) | 65.6(2) | 35.3(2) | -0.8(2) | 89.9(1) | 62.8(2) | 93.9(2) | 104.4(3) | 13.5(2) | 31.6(4) | -47.7 |
| 2.5 | 4.9(3) | 64.8(2) | 7.5(3) | 63.1(1) | 34.7(2) | 0.3(1) | 85.1(1) | 59.8(1) | 89.4(2) | 98.4(3) | 13.1(2) | 30.0(3) | -45.8 |
| 2.75 | 5.4(2) | 62.0(2) | 8.6(3) | 60.5(1) | 33.8(2) | 0.9(1) | 80.7(1) | 56.8(1) | 85.2(2) | 92.9(2) | 12.4(1) | 28.3(3) | -43.8 |
| **3** | **5.6(2)** | **59.4(1)** | **9.2(2)** | **57.9(1)** | **32.8(1)** | **1.2(1)** | **76.6(1)** | **54.1(1)** | **81.1(1)** | **87.8(2)** | **11.7(1)** | **26.6(2)** | -41.9 |
| 3.25 | 5.6(2) | 56.8(1) | 9.6(2) | 55.4(1) | 31.7(1) | 1.3(1) | 72.8(1) | 51.4(1) | 77.2(1) | 83.2(2) | 11.0(1) | 24.9(2) | -40.0 |
| 3.5 | 5.5(2) | 54.3(1) | 9.8(2) | 52.9(1) | 30.6(1) | 1.3(1) | 69.3(1) | 48.9(1) | 73.5(1) | 78.9(2) | 10.3(1) | 23.3(2) | -38.1 |
| 3.75 | 5.3(1) | 52.0(1) | 10.0(2) | 50.5(1) | 29.5(1) | 1.2(1) | 66.0(1) | 46.5(1) | 70.0(1) | 74.8(1) | 9.6(1) | 21.7(2) | -36.3 |
| 4 | 5.0(1) | 49.7(1) | 10.0(1) | 48.2(1) | 28.3(1) | 1.0(1) | 62.9(1) | 44.1(1) | 66.6(1) | 70.9(1) | 8.9(1) | 20.1(1) | -34.5 |
| 4.25 | 4.7(1) | 47.6(1) | 10.0(1) | 45.9(1) | 27.1(1) | 0.8(1) | 59.9(1) | 41.9(1) | 63.4(1) | 67.3(1) | 8.1(1) | 18.6(1) | -32.8 |
| $d_{\mathrm{Ti-Ti}}$ | 3.71064 | 3.71563 | 3.72299 | 3.73658 | 3.75094 | 3.75134 | 3.75604 | 3.75701 | 3.76798 | 3.77478 | 3.80463 | 3.81002 | |

| $U$ (eV) | $J_{13}$ (K) | $J_{14}$ (K) | $J_{16}$ (K) | $J_{19}$ (K) | $J_{20}$ (K) | $J_{21}$ (K) | $J_{22}$ (K) | $J_{23}$ (K) | $J_{24}$ (K) | $J_{26}$ (K) | $J_{27}$ (K) | $J_{29}$ (K) | $J_{35}$ (K) | $J_{36}$ (K) | $J_{38}$ (K) |
|---|---|---|---|---|---|---|---|---|---|---|---|---|---|---|---|
| 2 | -0.8(4) | 0.1(2) | -1.0(2) | 0.0(1) | 0.2(2) | 0.2(2) | -0.3(2) | 0.1(2) | 0.0(1) | 0.0(1) | -0.1(1) | -0.2(2) | 0.0(1) | -0.1(1) | 0.1(2) |
| 2.25 | -0.7(3) | 0.0(2) | -0.8(2) | 0.0(1) | 0.2(1) | 0.1(2) | -0.3(2) | 0.1(1) | 0.0(1) | 0.0(1) | -0.1(1) | -0.1(2) | 0.0(1) | -0.1(1) | 0.1(2) |
| 2.5 | -0.7(3) | -0.1(2) | -0.7(2) | 0.0(1) | 0.2(1) | 0.1(2) | -0.2(2) | 0.1(1) | 0.0(1) | 0.0(1) | -0.1(1) | -0.1(2) | 0.0(1) | 0.0(1) | 0.1(1) |
| 2.75 | -0.6(2) | -0.1(1) | -0.7(1) | 0.0(1) | 0.1(1) | 0.1(2) | -0.2(1) | 0.1(1) | 0.0(1) | 0.0(1) | -0.1(1) | -0.1(1) | 0.0(1) | 0.0(1) | 0.1(1) |
| 3 | **-0.6(2)** | **-0.2(1)** | **-0.6(1)** | **0.0(1)** | **0.1(1)** | **0.1(1)** | **-0.1(1)** | **0.0(1)** | **0.0(1)** | **0.0(1)** | **-0.1(1)** | **0.0(1)** | **0.0(1)** | **0.0(1)** | **0.1(1)** |
| 3.25 | -0.6(2) | -0.3(1) | -0.6(1) | 0.0(1) | 0.1(1) | 0.1(1) | -0.1(1) | 0.0(1) | 0.0(1) | 0.0(1) | 0.0(1) | 0.0(1) | 0.0(1) | 0.0(1) | 0.1(1) |
| 3.5 | -0.6(2) | -0.4(1) | -0.6(1) | 0.0(1) | 0.1(1) | 0.1(1) | -0.1(1) | 0.0(1) | 0.0(1) | 0.0(1) | 0.0(1) | 0.0(1) | 0.0(1) | 0.0(1) | 0.0(1) |
| 3.75 | -0.6(1) | -0.5(1) | -0.6(1) | 0.0(1) | 0.1(1) | 0.0(1) | -0.1(1) | 0.0(1) | 0.0(1) | 0.0(1) | 0.0(1) | 0.0(1) | 0.0(1) | 0.0(1) | 0.0(1) |
| 4 | -0.6(1) | -0.6(1) | -0.6(1) | 0.0(1) | 0.1(1) | 0.0(1) | -0.1(1) | 0.0(1) | 0.0(1) | 0.0(1) | 0.0(1) | 0.0(1) | 0.0(1) | 0.0(1) | 0.0(1) |
| 4.25 | -0.7(1) | -0.7(1) | -0.6(1) | 0.0(1) | 0.0(1) | 0.0(1) | -0.1(1) | 0.0(1) | 0.0(1) | 0.0(1) | 0.0(1) | 0.0(1) | 0.0(1) | 0.0(1) | 0.0(1) |
| $d_{\mathrm{Ti-Ti}}$ | 5.25214 | 5.2606 | 5.30592 | 5.73879 | 5.9747 | 6.06933 | 6.28482 | 6.38204 | 6.38253 | 6.39797 | 6.40136 | 6.45755 | 6.62097 | 6.72402 | 6.89181 |

We extrapolate the fitted lattice background to lower temperatures and estimate the magnetic contribution as

$$\frac{C_{\mathrm{mag}}(T)}{T} = \frac{C_p(T) - C_{\mathrm{lat}}(T)}{T}. \tag{S4}$$

## 5. CLASSICAL MAGNETIC ORDER

We determine the classical reference state of $CsBaTi_3F_{12}$ for the full DFT-derived Heisenberg Hamiltonian at $U = 3$ eV. We retain all nonzero exchange couplings, including the weak further-neighbour and interlayer interactions, and use classical spins of length $S = \frac{1}{2}$ at zero magnetic field. No single-ion or exchange anisotropy is included.

### A. Ordering vector and spin structure

We use generalized Luttinger–Tisza (LT) analysis [1, 2] for the 24-site primitive monoclinic cell. The Fourier-transformed exchange matrix is

$$\mathcal{J}_{\mu\nu}(\mathbf{q}) = \sum_{\mathbf{R}} J_{\mu\nu}(\mathbf{R}) \exp[2\pi i\, \mathbf{q} \cdot (\mathbf{R} + \mathbf{r}_\nu - \mathbf{r}_\mu)], \tag{S5}$$

where $\mu$ and $\nu$ label the Ti sites, $\mathbf{r}_\mu$ are their fractional coordinates, and $\mathbf{R}$ is a lattice translation. To account for the inequivalent sites, we add diagonal Lagrange parameters to $\mathcal{J}$, with one parameter for each of the six crystallographically inequivalent Ti sites and zero sum over the 24-site basis. At each wavevector we maximize the lowest eigenvalue $\lambda_{\min}(\mathbf{q})$ with respect to these parameters [2].

Supplementary Fig. 2(b) shows $\lambda_{\min}(\mathbf{q}) - \lambda$ in the $q_b = 0$ plane, where the minimum value $\lambda = -138.781905$ K occurs at $\mathbf{q}_0 = (0, 0, 0.5)$, in reciprocal-lattice units of the primitive monoclinic cell. The magnetic period is therefore doubled along $c$, giving a $1 \times 1 \times 2$ magnetic supercell. In the 48-site cell used for the cMC calculations, the same order has propagation vector $(0.5, 0, 0.5)$.

The lowest LT level at $\mathbf{q}_0$ is twofold degenerate. We construct a spin configuration from this subspace, impose the local spin-length constraints, and minimize the classical energy in the commensurate magnetic supercell. The resulting energy is $E/N = -17.347738$ K per spin, in agreement with $S^2\lambda/2$. An independent cMC configuration at $T = 0.001$ K on a 3072-site cluster has energy $E/N = -17.346737$ K and reproduces the same intralayer bond pattern.

Within each ruby layer the order is nearly collinear [Supplementary Fig. 2(a)]. The spins are parallel across $J_5$ and $J_{11}$ and antiparallel across the other ten nearest-neighbour bonds. Thus, each inequivalent triangle has two nearly parallel spins opposed to the third, with the frustration accommodated on its weakest edge, $J_5$ or $J_{11}$. In the relaxed state, deviations of the nearest-neighbour angles from $0^\circ$ or $180^\circ$ are below $0.11^\circ$. The isotropic Hamiltonian leaves the overall orientation of the spins in spin space arbitrary.

## B. Temperature dependence of the bond angles

We follow the development of the local spin correlations with zero-field cMC simulations on a $12 \times 6 \times 12$ supercell of the 48-site cell, containing 41472 spins. We use 40 temperatures between 15 and 0.1 K, with 1000 warmup lattice sweeps, with one Metropolis and one overrelaxation sweep each, and 1000 measurements at each temperature. For each nearest-neighbour bond type, we accumulate a normalized histogram $P_{J_n}(\theta_k; T)$ of the angle $\theta_{ij} = \arccos(\mathbf{S}_i \cdot \mathbf{S}_j/S^2)$ in bins of width $0.1^\circ$. Supplementary Fig. 3 shows the thermal mean angle,

$$\langle\theta\rangle_{J_n}(T) = \sum_k \theta_k P_{J_n}(\theta_k; T), \qquad \sum_k P_{J_n}(\theta_k; T) = 1\,. \tag{S6}$$

On cooling, the mean angles across $J_5$ and $J_{11}$ decrease towards parallel alignment, reaching $12.1^\circ$ and $10.7^\circ$, respectively, at 0.1 K. The mean angles across the other ten nearest-neighbour bonds instead increase towards antiparallel alignment and lie between $168.3^\circ$ and $175.3^\circ$ at the same temperature. The temperature-dependent local correlations thus approach the nearly collinear intralayer pattern found in the Luttinger-Tisza classical ground state.

## C. Field-dependent magnetization

The classical Monte Carlo simulations use spin vectors of fixed length $S = \frac{1}{2}$ and $g = 2$. For the comparison in Fig. 4(a) of the main text, we display the calculated magnetization against a rescaled field, $H_{\mathrm{plot}} = H_{\mathrm{cMC}}/\sqrt{3}$, leaving the magnetization unchanged. This phenomenological rescaling brings the classical high-field magnetization closer to the quantum saturation scale and serves only as a qualitative comparison. The choice of $\sqrt{3}$ is heuristically motivated by the ratio $\sqrt{S(S+1)}/S$ for $S = \frac{1}{2}$, which compares the quantum root-mean-square spin magnitude with the fixed classical spin length.

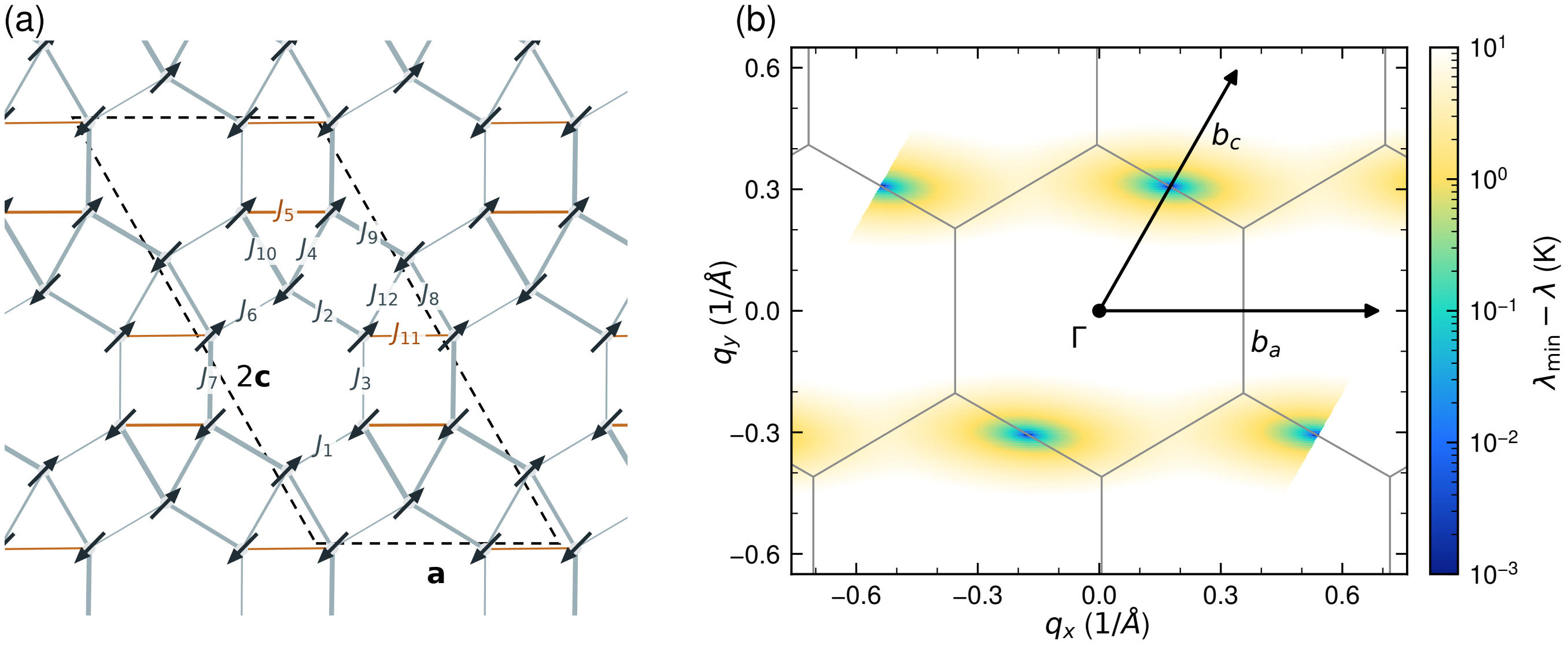



Supplementary Figure 2. Classical magnetic order of $CsBaTi_3F_{12}$. (a) Relaxed spin configuration in a representative ruby layer, projected onto the $ac$ plane. Arrows show the spin directions in an arbitrary spin-space orientation. Bond widths qualitatively indicate the exchange strengths. Orange bonds are $J_5$ and $J_{11}$, across which the spins align parallel. Spins across the blue-grey bonds are antiparallel. The dashed outline marks the $1 \times 1 \times 2$ magnetic supercell. (b) Generalized LT map of $\lambda_{\mathrm{min}} - \lambda$ at $q_b = 0$, with $\lambda = -138.781905$ K and a logarithmic colour scale. Grey lines mark Brillouin-zone boundaries. The Cartesian coordinates $q_x$ and $q_y$ lie in the reciprocal $ac$ plane, with $q_x$ parallel to $\mathbf{b}_a$; arrows indicate the primitive reciprocal vectors $\mathbf{b}_a$ and $\mathbf{b}_c$.

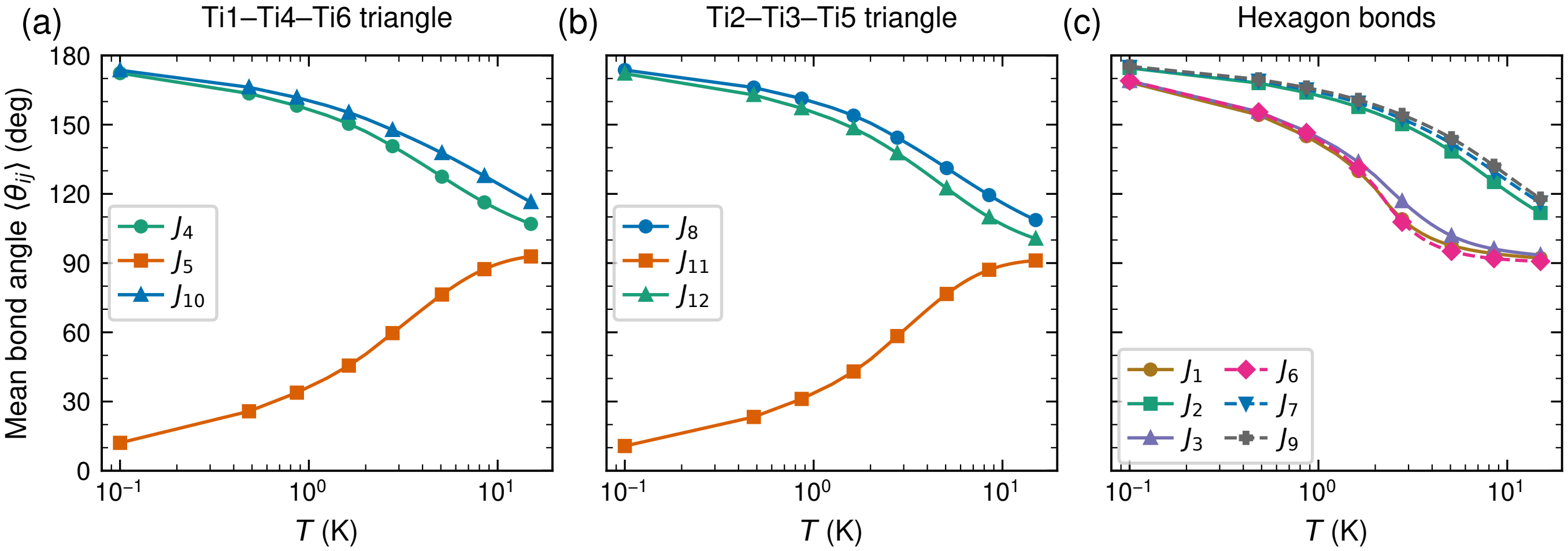


Supplementary Figure 3. Mean nearest-neighbour spin angles from zero-field cMC simulations of $CsBaTi_3F_{12}$, grouped into (a) the Ti1–Ti4–Ti6 triangle, (b) the Ti2–Ti3–Ti5 triangle, and (c) the six hexagon bonds. The averages are obtained from normalized angle histograms on a 41472-site cluster.

Supplementary Table 3. Diagonal on-site energies of the Wannier model in the local frame of each $TiF_6$ octahedron (eV, relative to $E_F$). $\Delta_1$ is the energy difference between the two lowest eigenvalues of the full $5 \times 5$ on-site block, and $w_{xy}$ is the $d_{xy}$ weight of the lowest eigenstate.

| Ti | $\varepsilon_{xy}$ | $\varepsilon_{xz}$ | $\varepsilon_{yz}$ | $\varepsilon_{x^2-y^2}$ | $\varepsilon_{z^2}$ | $\Delta_1$ (meV) | $w_{xy}$ (%) |
|---|---|---|---|---|---|---|---|
| Ti1 | 0.167 | 0.229 | 0.242 | 2.165 | 2.471 | 62 | 95.6 |
| Ti2 | 0.166 | 0.191 | 0.260 | 2.195 | 2.429 | 24 | 71.9 |
| Ti3 | 0.154 | 0.275 | 0.284 | 2.136 | 2.492 | 106 | 99.7 |
| Ti4 | 0.170 | 0.202 | 0.269 | 2.161 | 2.495 | 32 | 96.6 |
| Ti5 | 0.153 | 0.220 | 0.318 | 2.170 | 2.562 | 60 | 98.5 |
| Ti6 | 0.180 | 0.235 | 0.284 | 2.179 | 2.503 | 64 | 90.3 |

## 6. ADDITIONAL DENSITY FUNCTIONAL THEORY RESULTS

### A. Wannier model of the Ti 3$d$ bands

To understand why the nearest-neighbour couplings of $CsBaTi_3F_{12}$ vary by almost two orders of magnitude, we construct a tight-binding model of the Ti 3$d$ bands. The model is based on a non-spin-polarized calculation with the full-potential local orbital (FPLO) code [3], using the generalized gradient approximation [4] and a $4 \times 4 \times 4$ $k$ mesh. We use projective Wannier functions [5] for all five 3$d$ orbitals of the 24 Ti sites in the primitive cell. The resulting 120-orbital model reproduces the DFT bands of the Ti 3$d$ manifold. Relative to the Fermi level, the $t_{2g}$ bands lie between $-0.17$ and $0.53$ eV and the $e_g$ bands between $1.50$ and $3.14$ eV. With one electron per $Ti^{3+}$, the Fermi level lies near the bottom of the $t_{2g}$ manifold, so all on-site energies are positive.

The Ti sites have site symmetry $C_1$, so symmetry does not fix a local coordinate system. We orient the Wannier projectors of each Ti along the three pairs of opposite Ti–F bonds of its octahedron. The local $z$ axis follows the pair with the shortest mean bond length. The local $x$ axis follows the longest pair, and $y = z \times x$. The three axes are made exactly orthonormal by a least-squares fit to all six Ti–F bond directions. All six $TiF_6$ octahedra are compressed along $z$: the axial Ti–F bonds are 1.86–1.92 Å long, the equatorial ones 1.97–2.04 Å. The local $z$ axes are tilted by 10–22$^\circ$ from the $b$ axis, and their average is parallel to $b$. The $d_{xy}$ orbitals therefore lie approximately within the ruby layer.

Supplementary Table 3 lists the on-site energies in these local frames, and Supplementary Fig. 4 shows the resulting crystal-field levels. On all six Ti sites, $d_{xy}$ is the lowest orbital. The $d_{xz}$ and $d_{yz}$ orbitals lie 25–165 meV higher, and the $e_g$ orbitals about 2 eV higher. This order, $xy < xz, yz \ll x^2 - y^2 < z^2$, is the one expected for a compressed octahedron. The low site symmetry allows the orbitals to mix, but the off-diagonal on-site elements are small (2–33 meV within the $t_{2g}$ shell). The lowest crystal-field state therefore has more than 90% $d_{xy}$ character on all sites except Ti2. There the two lowest levels are only 24 meV apart, and the ground state is 72% $d_{xy}$ and 24% $d_{xz}$.

The splitting $\Delta_1$ between the two lowest levels (Supplementary Fig. 4) plays two roles. First, it sets how sensitive the

occupied orbital is to the small off-diagonal on-site elements. Where $\Delta_1$ is small, on Ti2 (24 meV) and Ti4 (32 meV), elements of 10–20 meV mix the orbitals appreciably, whereas the ground state stays close to $d_{xy}$ where $\Delta_1$ is large. This is why the two descriptions of the occupied orbital introduced below differ mainly for bonds that involve Ti2 or Ti4. Second, $\Delta_1$ indicates how well the orbital moment is quenched. On all sites it exceeds the largest exchange coupling, about 8 meV, by at least a factor of three, which supports the isotropic $S = \frac{1}{2}$ Heisenberg model of the main text. On Ti2, however, $\Delta_1$ is comparable to the spin–orbit coupling constant of the $Ti^{3+}$ ion, about 19 meV (154 $cm^{-1}$) [6]. A moderate orbital admixture, and with it anisotropic exchange and an anisotropic $g$ factor, can therefore be expected for the bonds of Ti2 ($J_6$, $J_7$, $J_8$ and $J_{11}$). Spin–orbit coupling is not included in our calculations. The exchange couplings themselves depend only weakly on $\Delta_1$. The $d_{xz}$ and $d_{yz}$ levels enter the ferromagnetic contribution, Eq. (S8) below, only through denominators of about 3 eV, so that their weight changes by only about 7% between $\Delta_b = 25$ and 165 meV at $U = 5$ eV.

## B. Superexchange estimates

We estimate the twelve nearest-neighbour couplings from the Wannier model. For each bond, we solve a two-site problem with two electrons exactly. It contains the full $5 \times 5$ on-site blocks of both Ti sites and the $5 \times 5$ inter-site hopping block of the Wannier model. On each site we add the Kanamori interaction [7]

$$
\begin{aligned}
H_{\mathrm{int}} = U \sum_{m} n_{m\uparrow} n_{m\downarrow} + U' \sum_{m \neq m'} n_{m\uparrow} n_{m'\downarrow} + (U' - J_{\mathrm{H}}) \sum_{m < m', \sigma} n_{m\sigma} n_{m'\sigma} \\
- J_{\mathrm{H}} \sum_{m \neq m'} c^{\dagger}_{m\uparrow} c_{m\downarrow} c^{\dagger}_{m'\downarrow} c_{m'\uparrow} + J_{\mathrm{H}} \sum_{m \neq m'} c^{\dagger}_{m\uparrow} c^{\dagger}_{m\downarrow} c_{m'\downarrow} c_{m'\uparrow},
\end{aligned}
\tag{S7}
$$

with $U' = U - 2J_{\mathrm{H}}$. We use $J_{\mathrm{H}} = 0.64$ eV [8], as in the energy mapping. The exchange coupling follows from the splitting of the lowest singlet and triplet, $J = E_T - E_S$. It includes the antiferromagnetic kinetic exchange as well as the ferromagnetic Hund's-rule processes via the empty $t_{2g}$ and $e_g$ orbitals. $U$ here is the interaction between the extended $d$-like Wannier functions. It is not identical to the $U$ of the GGA+$U$ calculations, so we give results for $U = 4$ and 5 eV, which generate reasonable results.

We consider two choices for the occupied orbital, which differ only in the on-site blocks. In the crystal-field (CF) model, we use the on-site blocks of the Wannier model as they are, so that each Ti holds its electron in the crystal-field ground

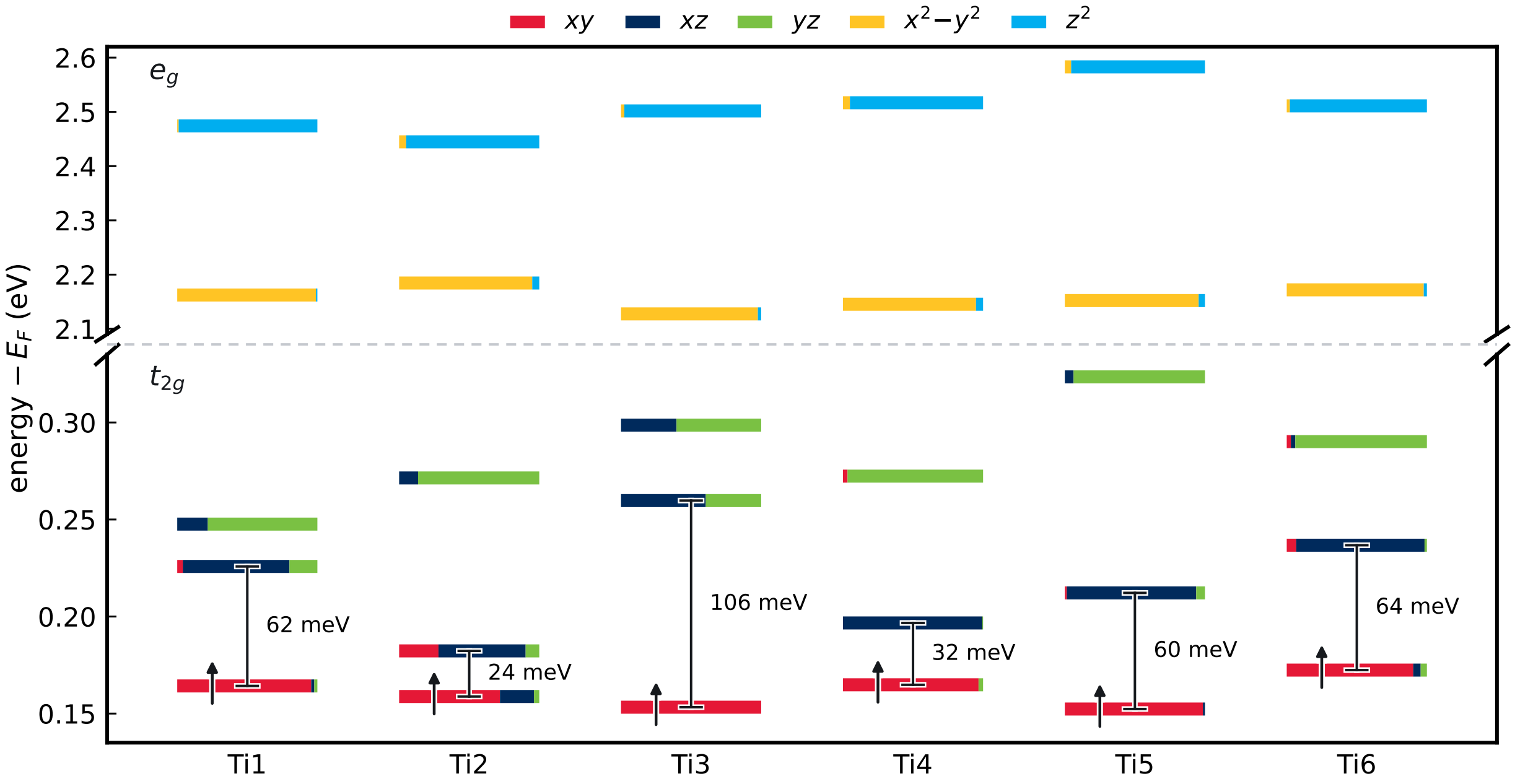


Supplementary Figure 4. Crystal-field levels of the six inequivalent Ti in the full Wannier model, i.e., the eigenvalues of the $5 \times 5$ on-site blocks in the local frames, relative to $E_F$. Note the break in the energy axis. Each level is divided according to the weights of the local $d$ orbitals in its eigenvector. Arrows mark the single electron of $Ti^{3+}$, and the numbers give the splitting $\Delta_1$ between the two lowest levels.

state of Supplementary Table 3. In the pure-$d_{xy}$ model, we set the three off-diagonal on-site elements within the $t_{2g}$ shell ($xy$–$xz$, $xy$–$yz$ and $xz$–$yz$) to zero on both sites. These elements are only 2–33 meV. The lowest on-site level is then the local $d_{xy}$ orbital, with an $e_g$ admixture below 0.1%. Everything else is the same in both models: the diagonal on-site energies, the on-site elements between $t_{2g}$ and $e_g$ orbitals, the full $5 \times 5$ inter-site hopping block and the interaction. The pure-$d_{xy}$ model is therefore not a downfolded single-orbital model. All ten orbitals of the two sites remain in the calculation, and hopping into the empty ones contributes to the exchange.

For pure $d_{xy}$ orbitals, we split each coupling into an antiferromagnetic and a ferromagnetic contribution, $J = J_{\mathrm{AFM}} + J_{\mathrm{FM}}$. $J_{\mathrm{AFM}}$ is the result of the two-site calculation with only the $d_{xy}$–$d_{xy}$ hopping kept. It is the kinetic exchange between the two singly occupied $d_{xy}$ orbitals, $J_{\mathrm{AFM}} \approx 4t_{xy,xy}^2/U$. The remainder, $J_{\mathrm{FM}} = J - J_{\mathrm{AFM}}$, comes from hopping from the occupied $d_{xy}$ orbital of one Ti into the empty orbitals $b$ of the other. In the intermediate state with two electrons on one Ti, Hund's coupling lowers the triplet below the singlet, so these processes favour parallel spins. To leading order,

$$J_{\mathrm{FM}} \approx -\sum_b |t_{xy,b}|^2 \left( \frac{1}{U - 3J_{\mathrm{H}} + \Delta_b} - \frac{1}{U - J_{\mathrm{H}} + \Delta_b} \right), \tag{S8}$$

where the sum runs over $b = d_{xz}, d_{yz}, d_{x^2-y^2}, d_{z^2}$ of both Ti, $t_{xy,b}$ is the hopping from $d_{xy}$ on one Ti to $b$ on the other, and $\Delta_b$ is the energy of $b$ above the $d_{xy}$ level of the Ti from which the electron hops.

Both leading-order expressions follow from second-order perturbation theory in the inter-site hopping. Without hopping, each Ti holds one electron in $d_{xy}$, and the singlet and triplet states of the two spins are degenerate. A virtual hop of an electron to the other Ti and back lowers the energy by $|t|^2/E$, where $E$ is the excitation energy of the intermediate state with two electrons on one Ti. Since the hopping conserves spin, the two electrons in the intermediate state carry the spin state of the pair, which we decompose with the projectors $P_S = \frac{1}{4} - \mathbf{S}_i \cdot \mathbf{S}_j$ and $P_T = \frac{3}{4} + \mathbf{S}_i \cdot \mathbf{S}_j$ onto the singlet and the triplet. If the electron hops into the occupied $d_{xy}$ orbital, the intermediate state is a doubly occupied $d_{xy}$ orbital with energy $U$. By the Pauli principle, it is reached only from the singlet, with amplitude $\sqrt{2}\, t_{xy,xy}$ because both spin configurations of the singlet contribute. Hops in both directions give

$$\Delta E_{xy} = -\frac{4t_{xy,xy}^2}{U} P_S = \frac{4t_{xy,xy}^2}{U} \left( \mathbf{S}_i \cdot \mathbf{S}_j - \frac{1}{4} \right). \tag{S9}$$

If the electron hops into an empty orbital $b$, the two electrons on the same Ti occupy different orbitals and can form a triplet or a singlet. In the Kanamori model, Eq. (S7), their energies are $U' - J_{\mathrm{H}} + \Delta_b = U - 3J_{\mathrm{H}} + \Delta_b$ and $U' + J_{\mathrm{H}} + \Delta_b = U - J_{\mathrm{H}} + \Delta_b$, respectively. Each such process therefore contributes

$$\begin{aligned} \Delta E_b &= -|t_{xy,b}|^2 \left( \frac{P_T}{U - 3J_{\mathrm{H}} + \Delta_b} + \frac{P_S}{U - J_{\mathrm{H}} + \Delta_b} \right) \\ &= \mathrm{const} - |t_{xy,b}|^2 \left( \frac{1}{U - 3J_{\mathrm{H}} + \Delta_b} - \frac{1}{U - J_{\mathrm{H}} + \Delta_b} \right) \mathbf{S}_i \cdot \mathbf{S}_j. \end{aligned} \tag{S10}$$

Comparison with $H = J\, \mathbf{S}_i \cdot \mathbf{S}_j$ gives $J_{\mathrm{AFM}} = 4t_{xy,xy}^2/U$ from Eq. (S9) and, after summation of Eq. (S10) over $b$ and both hopping directions, Eq. (S8). Since the triplet lies below the singlet, each of these terms is ferromagnetic. The expressions neglect processes beyond second order in the hopping, the pair-hopping term in the doubly occupied intermediate state, and the on-site mixing of $t_{2g}$ and $e_g$ orbitals. The difference of the $d_{xy}$ on-site energies of the two Ti, at most 26 meV, is negligible compared with $U$. At $U = 5$ eV, the leading-order expressions reproduce $J_{\mathrm{AFM}}$ from exact diagonalization to within 4% and follow the calculated $J_{\mathrm{FM}}$, with deviations of up to 14 K. All values given below are from the full two-site ED calculation.

Supplementary Fig. 5 illustrates the pure-$d_{xy}$ model. For a single bond, the hopping $t_{xy,xy}$ combines the two $d_{xy}$ orbitals into a bonding and an antibonding state, split by $\Delta_{\mathrm{BA}} = 2\sqrt{t_{xy,xy}^2 + \delta^2}$, where $2\delta$ is the difference of the two $d_{xy}$ on-site energies (at most 26 meV). In the Mott insulator, each Ti keeps its electron, and the splitting enters the exchange through virtual hopping. For $\delta = 0$, the antiferromagnetic contribution is $J_{\mathrm{AFM}} \approx 4t_{xy,xy}^2/U = \Delta_{\mathrm{BA}}^2/U$. The splitting increases from 124–132 meV for the four weakest bonds, $J_1$, $J_3$, $J_6$ and $J_{11}$, to 202–224 meV for $J_4$, $J_9$ and $J_{10}$. Supplementary Fig. 5(b) shows three examples, $J_{10}$, $J_5$ and $J_6$.

Supplementary Table 4 and Supplementary Fig. 6(a) compare the results with the energy mapping. With pure $d_{xy}$ orbitals, the twelve couplings come out in the same order as in the energy mapping for both values of $U$. At $U = 5$ eV, the Pearson correlation coefficient is 0.98 and the root-mean-square deviation is 7 K. Using the crystal-field ground states instead gives a weaker correlation (Pearson coefficient 0.80, rank correlation 0.83 at $U = 5$ eV). The largest deviations occur for $J_4$, $J_7$ and $J_8$, which involve Ti2 and Ti4, the two sites with the smallest crystal-field splitting $\Delta_1$. On these sites, the orbital mixing in the CF model is set by on-site matrix elements of only 10–20 meV. Such small elements need

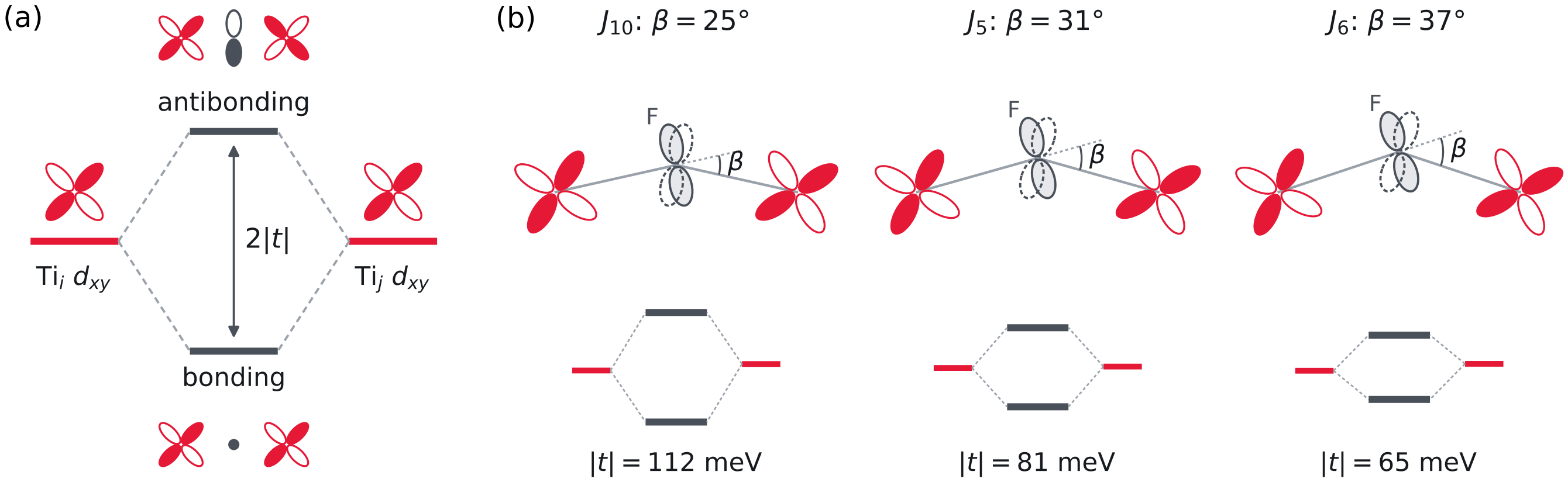


Supplementary Figure 5. Pure-$d_{xy}$ model of a nearest-neighbour bond. (a) The hopping $t = t_{xy,xy}$ combines the $d_{xy}$ orbitals of the two Ti into a bonding and an antibonding state. The bridging F lies on a nodal line of both $d_{xy}$ orbitals and couples to them through its $p$ orbital perpendicular to the bond (grey). In the antibonding state, the $d_{xy}$ lobes next to F are in phase and mix with the F $p$ orbital in an antibonding way. In the bonding state, their couplings to F cancel, and F does not contribute (dot). (b) Top view of the Ti–F–Ti bridge for three bonds with increasing in-layer bend $\beta$ (schematic geometry with the actual $\beta$). The F $p$ orbitals that couple to $d_{xy}$ on the left (filled) and right (dashed) Ti are perpendicular to the respective Ti–F bond and are therefore rotated against each other by $\beta$. Below each bridge are the $d_{xy}$ on-site energies (red) and the bonding and antibonding levels (grey) of that bond from the Wannier model, on a common energy scale.

Supplementary Table 4. Nearest-neighbour bonds and couplings from the Wannier model. “Bend” is the in-layer bend of the Ti–F–Ti bridge (see text), $|t_{xy,xy}|$ is the $d_{xy}$–$d_{xy}$ hopping, and $|t_{xy,x^2-y^2}|$ the hopping from $d_{xy}$ into the empty $x^2 - y^2$ orbital of the other Ti (root mean square of both directions), both in meV. The couplings (K) are from the two-site calculation, with the electron in the crystal-field (CF) ground state or in pure $d_{xy}$. $J_{\mathrm{AFM}}$ and $J_{\mathrm{FM}} = J - J_{\mathrm{AFM}}$ are the antiferromagnetic and ferromagnetic contributions for pure $d_{xy}$ at $U = 5$ eV, defined in the text. $J_{\mathrm{map}}$ is the DFT energy-mapping result of Table I in the main text.

| | | | | | | CF | pure $d_{xy}$ | | $U = 5$ eV | | |
|---|---|---|---|---|---|---|---|---|---|---|---|
| bond | sites | Ti–F–Ti | bend | $\lvert t_{xy,xy}\rvert$ | $\lvert t_{xy,x^2-y^2}\rvert$ | $U = 5$ | $U = 4$ | $U = 5$ | $J_{\mathrm{AFM}}$ | $J_{\mathrm{FM}}$ | $J_{\mathrm{map}}$ |
| $J_1$ | Ti1–Ti5 | $138.2^\circ$ | $35.7^\circ$ | 65.1 | 152.4 | −4.7 | −10.9 | 1.0 | 40.9 | −39.9 | 5.6 |
| $J_2$ | Ti3–Ti6 | $136.6^\circ$ | $29.5^\circ$ | 90.7 | 107.4 | 40.2 | 62.0 | 56.3 | 79.3 | −22.9 | 59.4 |
| $J_3$ | Ti1–Ti3 | $137.4^\circ$ | $35.6^\circ$ | 61.7 | 138.7 | 6.0 | −6.5 | 4.0 | 36.8 | −32.8 | 9.2 |
| $J_4$ | Ti4–Ti6 | $139.9^\circ$ | $29.8^\circ$ | 100.8 | 127.2 | 93.6 | 55.2 | 54.2 | 97.5 | −43.2 | 58.0 |
| $J_5$ | Ti1–Ti4 | $134.5^\circ$ | $31.5^\circ$ | 81.0 | 104.8 | 45.8 | 31.4 | 32.2 | 62.9 | −30.8 | 32.8 |
| $J_6$ | Ti2–Ti6 | $142.1^\circ$ | $36.9^\circ$ | 65.5 | 165.3 | 1.9 | −11.8 | 0.1 | 41.3 | −41.2 | 1.2 |
| $J_7$ | Ti2–Ti4 | $140.7^\circ$ | $28.5^\circ$ | 97.9 | 123.3 | 32.9 | 74.0 | 64.7 | 91.7 | −27.1 | 76.6 |
| $J_8$ | Ti2–Ti5 | $137.9^\circ$ | $33.4^\circ$ | 84.7 | 125.6 | 92.7 | 40.7 | 40.5 | 69.0 | −28.5 | 54.1 |
| $J_9$ | Ti4–Ti5 | $142.6^\circ$ | $25.4^\circ$ | 105.8 | 111.7 | 70.4 | 106.0 | 92.6 | 107.3 | −14.7 | 81.1 |
| $J_{10}$ | Ti1–Ti6 | $141.6^\circ$ | $25.2^\circ$ | 112.0 | 125.6 | 105.5 | 112.1 | 93.5 | 120.9 | −27.4 | 87.9 |
| $J_{11}$ | Ti2–Ti3 | $140.2^\circ$ | $35.1^\circ$ | 61.9 | 146.8 | 14.7 | −1.8 | 5.2 | 36.9 | −31.7 | 11.8 |
| $J_{12}$ | Ti3–Ti5 | $146.0^\circ$ | $32.7^\circ$ | 81.0 | 157.3 | 23.8 | 16.4 | 21.5 | 63.3 | −41.8 | 26.6 |

not be the same in the two calculations. The Wannier model is derived from a non-magnetic, metallic GGA state with partially filled $t_{2g}$ bands. The energy mapping instead uses spin-polarized GGA+$U$ states, in which each Ti carries one localized electron in a self-consistently determined orbital. The pure-$d_{xy}$ model is therefore not necessarily a more accurate description than the CF model. What it does is make the two-site calculation and the GGA+$U$ energy mapping consistent with each other, which suggests that the occupied orbital in the GGA+$U$ states is close to $d_{xy}$ on all sites. Because it reproduces the GGA+$U$ couplings, we use the pure-$d_{xy}$ model in the following to explain them.

### C. Origin of the variation of the couplings

Within the pure-$d_{xy}$ model, the couplings are controlled by the hopping $t_{xy,xy}$ between the occupied $d_{xy}$ orbitals. Supplementary Fig. 7 shows the antiferromagnetic and ferromagnetic contributions defined above for all twelve bonds. At $U = 5$ eV, $J_{\mathrm{AFM}}$ ranges from 37 to 121 K, while $J_{\mathrm{FM}}$ varies less, between $-15$ and $-43$ K (Supplementary Table 4). For the four weakest bonds, $J_1$, $J_3$, $J_6$ and $J_{11}$, the two contributions nearly cancel. A variation of $|t_{xy,xy}|$ by a factor of

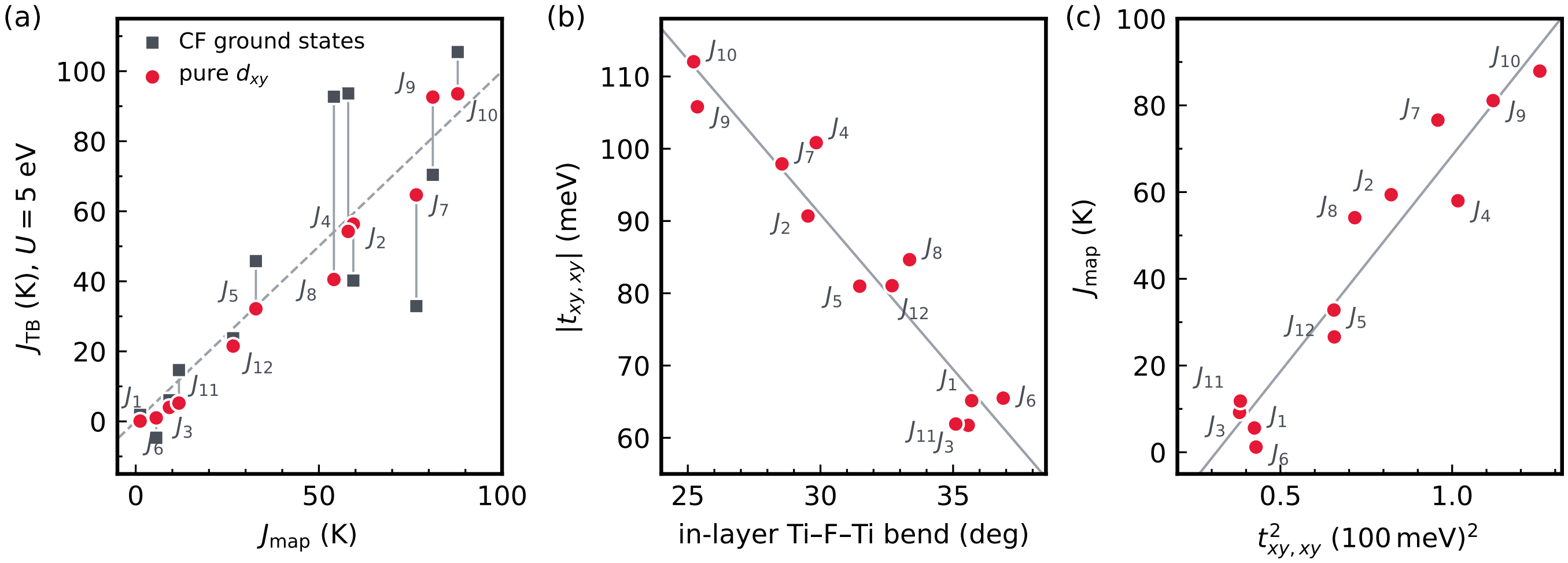


Supplementary Figure 6. (a) Couplings from the two-site Wannier-model calculation at $U = 5\,\text{eV}$ against the DFT energy mapping. Red circles: electron in pure $d_{xy}$. Dark grey squares: electron in the crystal-field ground state. Grey lines connect the two results for the same bond, and the dashed line marks equality. (b) Magnitude of the $d_{xy}$–$d_{xy}$ hopping against the in-layer bend of the Ti–F–Ti bridge, with a linear fit. (c) Energy-mapping couplings against $t^2_{xy,xy}$, with a linear fit.

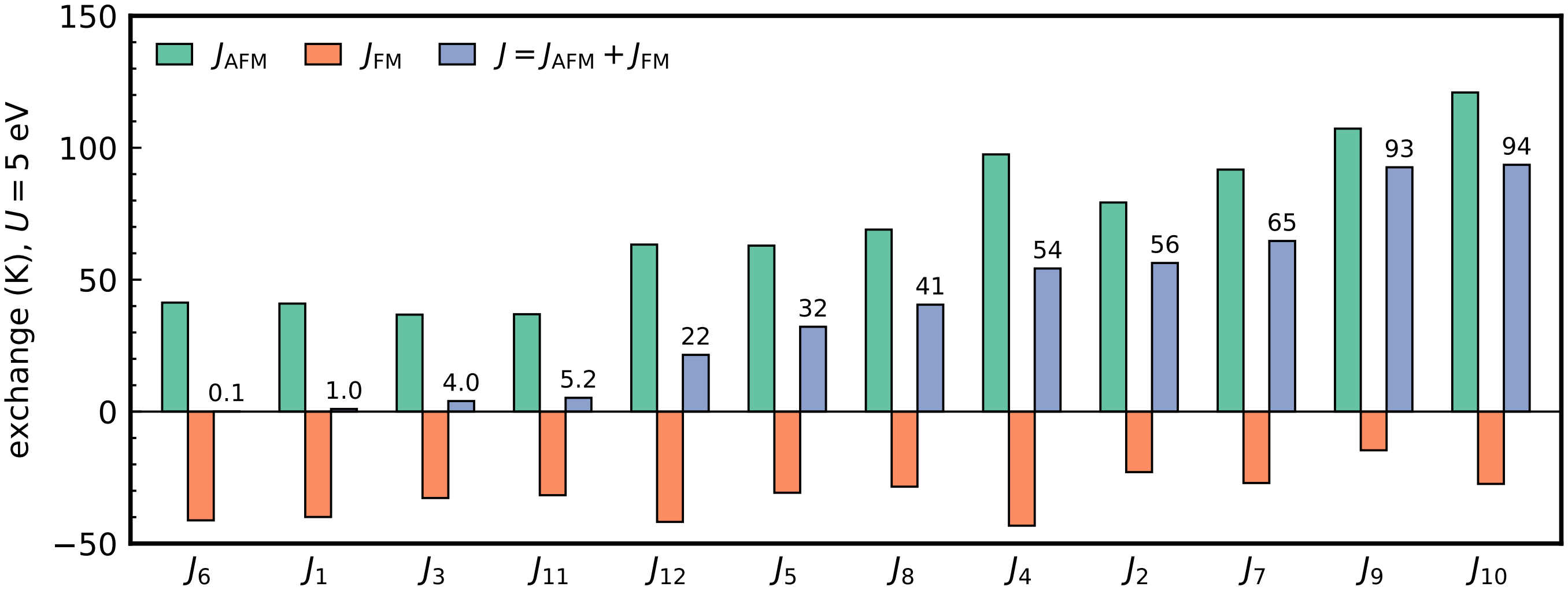


Supplementary Figure 7. Antiferromagnetic contribution $J_{\mathrm{AFM}}$ (green), ferromagnetic contribution $J_{\mathrm{FM}}$ (orange) and their sum $J$ (violet) for the twelve nearest-neighbour bonds in the pure-$d_{xy}$ model at $U = 5\,\text{eV}$, ordered by increasing $J$. The numbers give $J$ in K. $J_{\mathrm{AFM}}$ is calculated with only the $d_{xy}$–$d_{xy}$ hopping, and $J_{\mathrm{FM}} = J - J_{\mathrm{AFM}}$ arises from hopping into the empty orbitals. In this figure, the colours denote exchange contributions, not orbitals.

1.8, from 62 to 112 meV (Supplementary Table 4), therefore produces a variation of $J$ by almost two orders of magnitude. The energy-mapping couplings depend linearly on $t^2_{xy,xy}$ [Supplementary Fig. 6(c), Pearson coefficient 0.96]. The fit $J_{\mathrm{map}} = 99.7\,\mathrm{K} \times (t_{xy,xy}/100\,\mathrm{meV})^2 - 31\,\mathrm{K}$ corresponds to $4t^2/U$ with $U \approx 4.7\,\text{eV}$ and an average $J_{\mathrm{FM}} \approx -31$ K.

The hopping proceeds via the $p$ orbital of the bridging F that lies in the $xy$ plane of the Ti and is perpendicular to the Ti–F bond. Its magnitude depends on how the Ti–F–Ti bridge is bent. Bending perpendicular to the layer arises mainly from the relative tilt of neighbouring octahedra (21–42$^\circ$ between their local $z$ axes). Because the bridging F stays within 3.3$^\circ$ of the $xy$ plane of each Ti, this bending hardly changes the hopping. Bending within the layer instead rotates the F $p$ orbitals that couple to $d_{xy}$ on the two sites against each other [Supplementary Fig. 5(b)]. We quantify it by the in-layer bend, defined as $180^\circ$ minus the Ti–F–Ti angle after both Ti–F bonds are projected onto the $ac$ plane. The in-layer bend ranges from 25 to 37$^\circ$ and correlates with $|t_{xy,xy}|$ [Supplementary Fig. 6(b), Pearson coefficient $-0.96$] and with $J_{\mathrm{map}}$ (coefficient $-0.95$). The full Ti–F–Ti angle combines both kinds of bending, and its correlation with $J_{\mathrm{map}}$ is only 0.12. The weak bonds $J_1$, $J_3$, $J_6$ and $J_{11}$ are those with the largest in-layer bend, 35–37$^\circ$. The strongest bonds, $J_9$ and $J_{10}$, have the smallest, 25$^\circ$.

$J_{\mathrm{FM}}$ also varies from bond to bond, between $-15$ K ($J_9$) and $-43$ K ($J_4$) at $U = 5$ eV (Supplementary Fig. 7). Repeating the calculation with the hoppings from $d_{xy}$ into only the $e_g$ or only the $t_{2g}$ orbitals shows that it is dominated by the $e_g$ channel, which contributes $-11$ to $-32$ K. Hopping into $d_{xz}$ and $d_{yz}$ contributes only between $-9$ and $+9$ K. The $e_g$ orbitals lie about 2 eV above $d_{xy}$ (Supplementary Table 3 and Supplementary Fig. 4), which reduces their weight in Eq. (S8), but the hoppings into them are large: 105–165 meV into $x^2 - y^2$ (Supplementary Table 4) and 59–90 meV into $z^2$, against 37–70 meV into $d_{xz}$ and $d_{yz}$. The hopping into $x^2 - y^2$ is controlled by the same in-layer bend as $t_{xy,xy}$. In a straight bridge, the F $p$ orbital that couples to $d_{xy}$ on one Ti is perpendicular to the bond to the other Ti and does not couple to the $x^2 - y^2$ orbital there, whose lobes point at F. In a bent bridge [Supplementary Fig. 5(b)], this $p$ orbital acquires a component along the other Ti–F bond, and $|t_{xy,x^2-y^2}|$ grows with the in-layer bend (Pearson coefficient 0.70). The in-layer bend therefore weakens the couplings in two ways: it reduces $J_{\mathrm{AFM}}$ and makes $J_{\mathrm{FM}}$ more negative (Pearson coefficient of $J_{\mathrm{FM}}$ with the bend $-0.64$). For $J_1$ and $J_6$, which have two of the largest bends, the antiferromagnetic contribution of 41 K is almost exactly cancelled by $J_{\mathrm{FM}} = -40$ and $-41$ K. The smaller hopping into $d_{xz}$ and $d_{yz}$ follows instead the relative tilt of neighbouring octahedra (Pearson coefficient 0.73).

---



\end{document}